\pdfoutput=1
\documentclass[a4paper,UKenglish,cleveref,notab,thm-restate,nolineno]{socg-lipics-v2021}

\usepackage{lineno}
\usepackage{amsmath,amsthm,amsfonts,amssymb}
\usepackage{graphicx}
\usepackage{mathtools}
\usepackage{comment}
\usepackage{tikz}
\usetikzlibrary{arrows.meta,calc,decorations.pathreplacing,intersections}
\usepackage{xcolor}
\usepackage{import}
\usepackage{transparent}

\newcommand{\Av}{\operatorname{Av}}

\definecolor{greencurve}{RGB}{0,180,25}
\definecolor{redcurve}{RGB}{210,40,40}
\definecolor{outerblue}{RGB}{35,70,180}
\definecolor{cyancurve}{RGB}{0,150,170}
\definecolor{pinkcurve}{RGB}{220,60,170}
\definecolor{orangecurve}{RGB}{220,120,40}
\definecolor{blueblack}{rgb}{0,0,.7}
\newcommand{\emphdef}[1]{\textcolor{blueblack}{\emph{\textbf{#1}}}}
\setkeys{Gin}{draft=false}

\newtheorem*{maintheorem}{Main Theorem}
\DeclareRobustCommand{\mainthm}{%
  \hyperref[thm:extremal-characterization]{Main Theorem}}

\hideLIPIcs
\title{Characterizing Touching Graphs of Bi-infinite $1$-intersecting Curve Arrangements}
\titlerunning{Characterizing Touching Graphs of Bi-infinite $1$-intersecting Curve Arrangements}
\author{Niloufar Fuladi}{Charles University, Prague, Czech Republic}{nfuladi@iuuk.mff.cuni.cz}{}{}
\author{Morteza Saghafian}{Algorithm and Complexity Group, TU Wien, Vienna, Austria}{msaghafi@ac.tuwien.ac.at}{https://orcid.org/0000-0002-4201-5775}{}
\authorrunning{N. Fuladi and M. Saghafian}

\Copyright{Niloufar Fuladi and Morteza Saghafian}

\hypersetup{
  pdftitle={Characterizing Touching Graphs of Bi-infinite $1$-intersecting Curve Arrangements},
  pdfauthor={Niloufar Fuladi and Morteza Saghafian},
  pdfsubject={Touching graphs, pseudocircle reductions, and non-inversion graphs},
  pdfkeywords={touching graphs, bi-infinite curves, pseudocircles, x-monotone curves, permutation graphs, pattern avoidance}
}

\begin{document}
\maketitle

\begin{abstract}
We study the structure of touching graphs of simple $1$-intersecting
arrangements of bi-infinite curves. We show that a graph is realizable as the touching graph
of a simple precisely $1$-intersecting arrangement of bi-infinite
curves if and only if it is a forest of caterpillars or consists of an odd cycle with pendant
vertices attached to its vertices. Moreover, such an arrangement can be mapped to an $x$-monotone arrangement by a homeomorphism of the plane if and only if its touching graph is a forest. As a consequence, such an arrangement of
$n$ curves has at most $n$ touchings, and this bound is tight for
$n\geq 3$.

To characterize and realize the acyclic touching graphs, we study
ordered touching graphs of bi-infinite $x$-monotone curves. We characterize
them by three local conditions, defining the class of \emph{holy} graphs,
and give a constructive geometric realization of every holy graph.
This yields an alternative proof of the known sharp bound of $n-1$
touchings. Moreover, the realizable ordered touching graphs are
enumerated by the odd-indexed Fibonacci numbers.

Finally, when disjoint pairs are allowed, we provide an alternative
proof of the $O(n^{3/2})$ upper bound on the number of touchings,
using a reduction to pseudocircle arrangements that transforms
every touching into a distinct bigon face.
\end{abstract}

\section{Introduction}\label{sec:introduction}

An arrangement of curves is \emphdef{$1$-intersecting} if each pair has \emph{at most} one common point, and \emphdef{precisely $1$-intersecting} if each pair has \emph{exactly} one common point. Every intersection considered here is either a \emphdef{crossing}, at which the two curves locally pass from one side of each other to the other side, or a \emphdef{touching (tangency)} point, at which they meet without crossing. We use the terms touching and tangency interchangeably. All curves are \emphdef{simple}, i.e., without any self-intersection, and an arrangement is \emphdef{simple} if no three curves pass through the same point.
The following conjecture motivates the study of these arrangements~\cite{ackerman2024tangencies,ackerman2026maximum}.

\begin{conjecture}[J\'anos Pach]\label{conj:main}
In a simple precisely $1$-intersecting arrangement of $n$ curves, the number of touching points is $O(n)$.
\end{conjecture}

A curve is \emphdef{bi-infinite} if it is the image of an embedding
$\gamma:\mathbb{R}\to\mathbb{R}^2$ such that
$\|\gamma(t)\|\to\infty$ as $t\to-\infty$ and as $t\to+\infty$. A curve is \emphdef{$x$-monotone} if every vertical line intersects it
in at most one point. By the definition of bi-infiniteness, both ends of a curve escape every compact subset of the plane; no monotonicity or direction of escape is required. We call bi-infinite curves \emphdef{arbitrary} when no $x$-monotonicity assumption is imposed.

Ackerman and Keszegh proved Conjecture~\ref{conj:main}
for simple precisely $1$-intersecting arrangements of
$x$-monotone curves~\cite{ackerman2024tangencies} and
obtained the sharp bound $n-1$ for bi-infinite
$x$-monotone curves~\cite{ackerman2026maximum}.

An $O(n)$ upper bound for simple precisely $1$-intersecting arrangements of bi-infinite curves can be deduced from Theorem~2 of Gy\"orgyi, Hujter, and Kisfaludi-Bak~\cite{gyorgyi2018touching}, although this consequence is not explicitly stated in their paper. Their theorem gives an $O(q^2n)$ bound, where $q$ is the number of faces containing curve endpoints in the graph formed by the intersection points and the subarcs between consecutive intersections. After truncating the curves to a disk, all endpoints lie in the unbounded face of this graph, so $q=1$.

Our focus is on the structure behind these extremal bounds. Given a simple $1$-intersecting arrangement $C$, its \emphdef{touching graph} $K_C$ has one vertex for each curve and an edge for each touching pair. We write $t(C)=|E(K_C)|$ for the number of touchings. A graph $G$ is \emphdef{realizable} if $G\cong K_C$ for
some simple precisely $1$-intersecting arrangement $C$
of bi-infinite curves; we say that $C$ realizes $G$. Rather than asking only how many touchings an arrangement can have, we ask which graphs can arise as its touching graph, and in particular which graphs attain the maximum number of touchings. We first characterize all touching graphs of arbitrary precisely $1$-intersecting arrangements of bi-infinite curves, and show that the absence of cycles in the touching graph is exactly the condition under which the arrangement can be made $x$-monotone by a homeomorphism of the plane. Under the assumption of $x$-monotonicity, we obtain a complete characterization of all ordered touching graphs. As a consequence, we obtain exact
bounds on the maximum number of touchings for these arrangements.

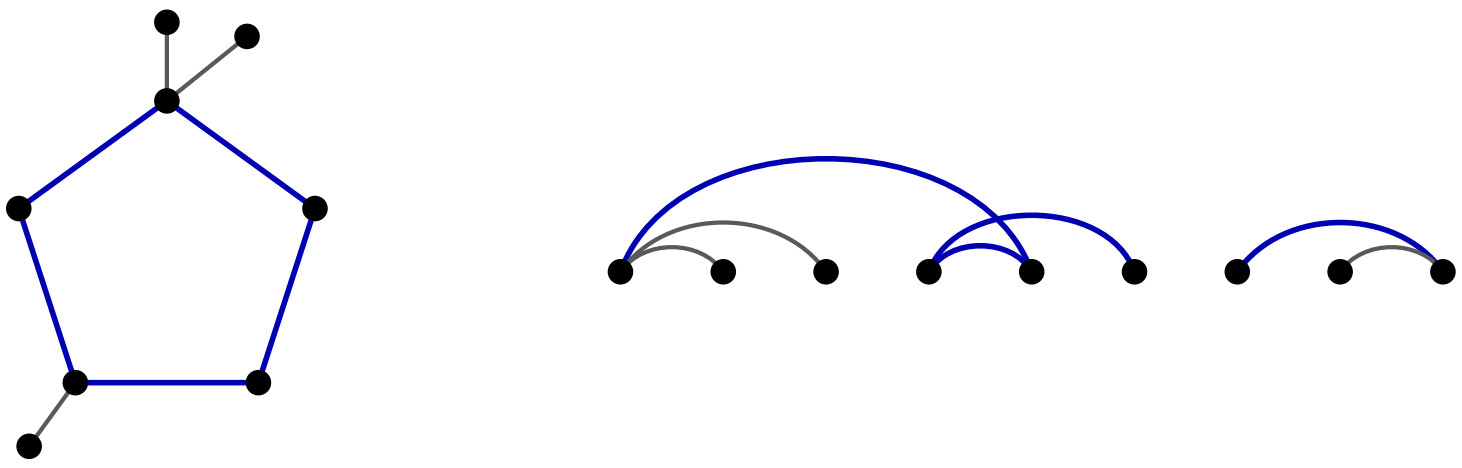
\begin{figure}[h]
\centering
\begin{tikzpicture}[font=\small,vertex/.style={circle,fill=black,inner sep=1.7pt},
    core/.style={blue!70!black,line width=1.05pt},leaf/.style={black!65,line width=.8pt}]
  \begin{scope}[xshift=-3.0cm]
    \foreach \i in {0,...,4}{\coordinate (v\i) at ({90+72*\i}:1.03);}
    \draw[core] (v0)--(v1)--(v2)--(v3)--(v4)--cycle;
    \coordinate (u0) at (90:1.55);
     \coordinate (t0) at (70:1.55);
    \coordinate (u1) at (234:1.55);
    \draw[leaf] (v0)--(u0) (v2)--(u1) (v0)--(t0);
    \foreach \i in {0,...,4}{\node[vertex] at (v\i) {};}
    \node[vertex] at (u0) {};\node[vertex] at (t0) {}; \node[vertex] at (u1) {};

  \end{scope}
  \begin{scope}[xshift=0cm,yshift=-.10cm,x=.68cm,y=.68cm]
    \foreach \i in {1,...,9}{\coordinate (m\i) at (\i-1,0);}
    \draw[core] (m1) to[out=70,in=110] (m5);
    \draw[core] (m4) to[out=70,in=110] (m6);
    \draw[core] (m4) to[out=60,in=120] (m5);
    \draw[leaf] (m1) to[out=55,in=125] (m2);
      \draw[leaf] (m1) to[out=55,in=125] (m3);

    \draw[core] (m7) to[out=55,in=125] (m9);
    \draw[leaf] (m8) to[out=55,in=125] (m9);
    \foreach \i in {1,...,9}{\node[vertex] at (m\i) {};}

  \end{scope}
\end{tikzpicture}
\caption{Two classes of touching graphs for precisely $1$-intersecting arrangements of bi-infinite curves. Left: an odd cycle with pendant vertices. Right: a forest of caterpillars.}
\label{fig:extremal-graph-comparison}
\end{figure}

Our main result is the characterization of all realizable
touching graphs, see Figure~\ref{fig:extremal-graph-comparison}.
Recall that a \emph{caterpillar} is a tree in which
all non-leaf vertices lie on a single path.

\begin{maintheorem}\phantomsection\label{thm:extremal-characterization}
A graph $G$ is isomorphic to the touching graph of a simple precisely $1$-intersecting arrangement of bi-infinite curves if and only if it is either
\begin{enumerate}
    \item a forest of caterpillars, or
    \item an odd cycle with pendant vertices, each attached to a vertex of the cycle.
\end{enumerate}
\end{maintheorem}

The following theorem establishes that in the acyclic case, the arrangement is $x$-monotone up to a homeomorphism of the plane.

\begin{restatable}{theorem}{monotonization}\label{thm:monotonization}
Let $C$ be a simple precisely $1$-intersecting arrangement of bi-infinite curves. Then there exists a homeomorphism of the plane that maps $C$ to an arrangement of bi-infinite $x$-monotone curves if and only if $K_C$ is a forest.
\end{restatable}

Theorem~\ref{thm:monotonization} extends the classical
sweepability of pseudoline arrangements, in which every
pair of curves crosses exactly once~\cite{felsner2001sweeps}.
By Lemma~\ref{lem:normalization}, the monotone representation
can be chosen so that a vertical sweep line meets every curve
exactly once throughout the sweep. Crossings reverse the relative
order of two curves along the sweep line, whereas touchings
preserve it. The presence of a cycle in the touching graph
is precisely the obstruction to such a topological sweep.

\begin{figure}[ht]
    \centering
    \begin{minipage}{0.4\textwidth}
\begin{tikzpicture}[x=.8cm,y=.8cm, scale=.48]

\coordinate (t65) at (1.2,5.5);
\coordinate (t32) at (2.2,2.5);
\coordinate (t42) at (9.2,3.5);
\coordinate (t62) at (12.4,3.5);
\coordinate (t13) at (16.8,5.5);

\draw[
    magenta!60,
    line width=1.5pt,
    line cap=round,
    line join=round
]
    (0,6)
    -- (0.8,6)
    .. controls (0.98,6) and (1.02,5.5) .. (t65)
    .. controls (1.38,5.5) and (1.42,6) .. (1.6,6)

    -- (10.1,6)
    -- (10.7,5)

    -- (11.1,5)
    -- (11.7,4)

    -- (12.0,4)
    .. controls (12.18,4) and (12.22,3.5) .. (t62)
    .. controls (12.58,3.5) and (12.62,4) .. (12.8,4)

    -- (14.3,4)
    -- (14.9,3)

    -- (18,3);

\draw[
    blue!70,
    line width=1.5pt,
    line cap=round,
    line join=round
]
    (0,5)
    -- (0.8,5)
    .. controls (0.98,5) and (1.02,5.5) .. (t65)
    .. controls (1.38,5.5) and (1.42,5) .. (1.6,5)

    -- (3.7,5)
    -- (4.3,4)

    -- (4.7,4)
    -- (5.3,3)

    -- (5.7,3)
    -- (6.3,2)

    -- (6.7,2)
    -- (7.3,1)

    -- (18,1);

\draw[
    brown!80!orange,
    line width=1.5pt,
    line cap=round,
    line join=round
]
    (0,4)

    -- (3.7,4)
    -- (4.3,5)

    -- (7.9,5)
    -- (8.5,4)

    -- (8.8,4)
    .. controls (8.98,4) and (9.02,3.5) .. (t42)
    .. controls (9.38,3.5) and (9.42,4) .. (9.6,4)

    -- (11.1,4)
    -- (11.7,5)

    -- (15.3,5)
    -- (15.9,4)

    -- (18,4);

\draw[
    black!85,
    line width=1.5pt,
    line cap=round,
    line join=round
]
    (0,3)
    -- (1.8,3)

    .. controls (1.98,3) and (2.02,2.5) .. (t32)
    .. controls (2.38,2.5) and (2.42,3) .. (2.6,3)

    -- (4.7,3)
    -- (5.3,4)

    -- (7.9,4)
    -- (8.5,5)

    -- (10.1,5)
    -- (10.7,6)

    -- (16.4,6)
    .. controls (16.58,6) and (16.62,5.5) .. (t13)
    .. controls (16.98,5.5) and (17.02,6) .. (17.2,6)

    -- (18,6);

\draw[
    green!60!black,
    line width=1.5pt,
    line cap=round,
    line join=round
]
    (0,2)
    -- (1.8,2)

    .. controls (1.98,2) and (2.02,2.5) .. (t32)
    .. controls (2.38,2.5) and (2.42,2) .. (2.6,2)

    -- (5.7,2)
    -- (6.3,3)

    -- (8.8,3)
    .. controls (8.98,3) and (9.02,3.5) .. (t42)
    .. controls (9.38,3.5) and (9.42,3) .. (9.6,3)

    -- (12.0,3)
    .. controls (12.18,3) and (12.22,3.5) .. (t62)
    .. controls (12.58,3.5) and (12.62,3) .. (12.8,3)

    -- (13.3,3)
    -- (13.9,2)

    -- (18,2);

\draw[
    red!75,
    line width=1.5pt,
    line cap=round,
    line join=round
]
    (0,1)

    -- (6.7,1)
    -- (7.3,2)

    -- (13.3,2)
    -- (13.9,3)

    -- (14.3,3)
    -- (14.9,4)

    -- (15.3,4)
    -- (15.9,5)

    -- (16.4,5)
    .. controls (16.58,5) and (16.62,5.5) .. (t13)
    .. controls (16.98,5.5) and (17.02,5) .. (17.2,5)

    -- (18,5);

\foreach \x/\y in {
    4.0/4.5,
    5.0/3.5,
    6.0/2.5,
    7.0/1.5,
    8.2/4.5,
    10.4/5.5,
    11.4/4.5,
    13.6/2.5,
    14.6/3.5,
    15.6/4.5
}{
    \fill[black] (\x,\y) circle (3pt);
}

\node[black,left,font=\large]      at (0,6) {$6$};
\node[black,left,font=\large]         at (0,5) {$5$};
\node[black,left,font=\large] at (0,4) {$4$};
\node[black,left,font=\large]        at (0,3) {$3$};
\node[black,left,font=\large]  at (0,2) {$2$};
\node[black,left,font=\large]          at (0,1) {$1$};

\node[black,right, font=\large] at (18,6) {$3$};
\node[black,right,font=\large]          at (18,5) {$1$};
\node[black,right,font=\large] at (18,4) {$4$};
\node[black,right,font=\large]      at (18,3) {$6$};
\node[black,right,font=\large]  at (18,2) {$2$};
\node[black,right,font=\large]         at (18,1) {$5$};

\end{tikzpicture}
\end{minipage}
\hspace{2cm}\hfill
\begin{minipage}{0.4\textwidth}

\begin{tikzpicture}[
    x=0.55cm,
    y=0.7cm,
    line cap=round,
    scale=.65,
    line join=round,
    every node/.style={font=\small}
]

    \foreach \x/\lab in {2/{$1$},4/{$2$},6/{$3$},8/{$4$},10/{$5$},12/{$6$}}
  \node[black] at (\x,8.4) {\lab};

\draw[black, line width=1.2pt]

  (2,8.8) .. controls (3.5,10) and (4.5,10) .. (6,8.8)
   (4,8.8) .. controls (5.5,10) and (6.5,10) .. (8,8.8)
  (4,8.8) .. controls (4.75,9.2) and (5.25,9.2) .. (6,8.8)
   (10,8.8) .. controls (10.75,9.2) and (11.25,9.2) .. (12,8.8)
   (4,8.8) .. controls (7,11) and (9,11) .. (12,8.8);

\foreach \x in {2,4,6,8,10,12}
  \fill[black] (\x,8.8) circle (1.5pt);

\end{tikzpicture}
\end{minipage}
    \caption{Left: a simple precisely $1$-intersecting arrangement $C$ of bi-infinite $x$-monotone curves with five touching pairs and ten crossing pairs. Right: An ordered touching graph realizing $C$.}
    \label{fig:wiring-diagram}
\end{figure}
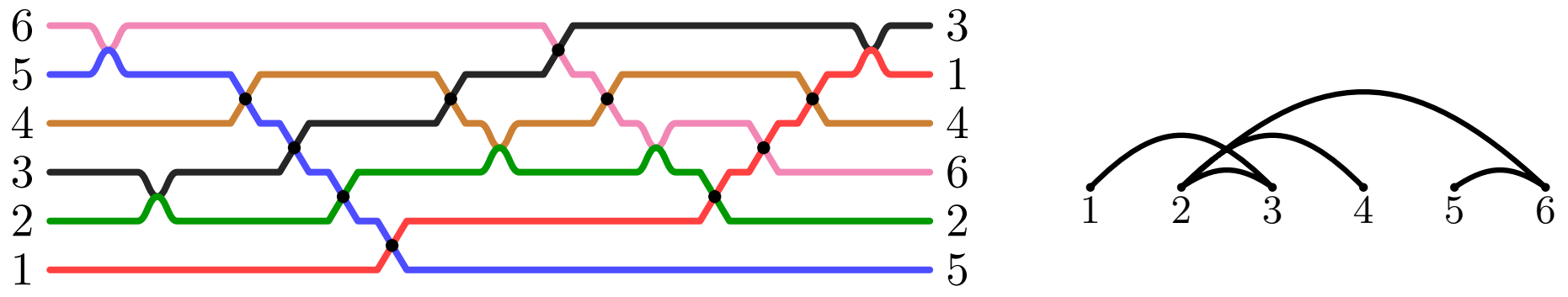

To characterize the acyclic touching graphs in the \mainthm{},
it therefore suffices to study $x$-monotone arrangements.
Label the curves $1,\ldots,n$ from bottom to top sufficiently
far to the left and retain these labels in $K_C$.
A graph on the ordered vertex set $[n]=\{1,\ldots,n\}$
is \emphdef{realizable} if it is the touching graph of a
simple precisely $1$-intersecting arrangement of bi-infinite
$x$-monotone curves labeled in this way; see Figure~\ref{fig:wiring-diagram}.

We call an ordered graph on $[n]$ \emphdef{holy} if it satisfies the following three conditions:
\begin{itemize}
    \item[(H1)] If $(i,m)$ is an edge and $i<r<m$, then $(i,r)$ or $(r,m)$ is an edge.
    \item[(H2)] If $i<j<k$, then $(i,j)$ and $(j,k)$ are not both edges.
    \item[(H3)] If $i<j<k<m$ and $(i,m)$ is an edge, then $(j,k)$ is not an edge.
\end{itemize}

Here, we provide a constructive characterization of all realizable ordered touching graphs.

\begin{restatable}{theorem}{characterize}\label{thm:characterization}
A graph on the ordered vertex set $[n]$ is realizable as the touching graph of a simple precisely $1$-intersecting arrangement of bi-infinite $x$-monotone curves if and only if it is holy.
\end{restatable}
Theorem~\ref{thm:characterization} also admits a formulation
in terms of permutations. Let $\pi_C$ denote the bottom-to-top
order of the curves of $C$ sufficiently far to the right,
called the \emphdef{final-order permutation}.
For $\pi\in S_n$, its non-inversion graph $N(\pi)$ has edges
$(i,j)$, $i<j$, whenever $\pi^{-1}(i)<\pi^{-1}(j)$.
In particular, $K_C=N(\pi_C)$.
Theorem~\ref{thm:characterization} and its proof show that
the realizable ordered touching graphs are precisely the
forest non-inversion graphs. By reversing the permutation
and using the characterization of forest inversion graphs~\cite{acan2016random}, the realizable final-order permutations
are precisely those avoiding $123$ and $2143$, denoted by
$\Av_n(123,2143)$.

If the vertex order is not prescribed, the touching graphs of $x$-monotone arrangements are precisely the forests of
caterpillars (Corollary~\ref{cor:unordered-characterization}).
Together with Theorem~\ref{thm:monotonization}, this characterizes
the acyclic class of the \mainthm{}.
Note that not every ordering of a forest of caterpillars is
realizable: the path with edges $(1,2)$ and $(2,3)$, for
instance, violates (H2).

Our characterizations imply the following sharp bounds.
The bound for $x$-monotone curves was previously established
by Ackerman and Keszegh~\cite[Theorem~7]{ackerman2026maximum}.

\begin{corollary}\label{cor:extremal-bounds}
For $n\geq3$, the maximum number of touchings in a simple
precisely $1$-intersecting arrangement of $n$ bi-infinite
curves is $n$. If the curves are additionally $x$-monotone,
the maximum is $n-1$. For $n=1,2$, both maxima are $n-1$.
\end{corollary}

\begin{restatable}{proposition}{enumeration}\label{prop:enumeration}
Let $f(n)$ denote the number of realizable ordered
touching graphs on $[n]$. With $f(0)=f(1)=1$,
we have $f(n)=3f(n-1)-f(n-2)$ for $n\geq2$. Thus,
$f(n)=F_{2n-1}$ for $n\geq1$, where $F_n$ denotes the
$n$-th Fibonacci number with $F_1=F_2=1$. For $n\geq2$, exactly $2^{n-2}$ realizable ordered
touching graphs have $n-1$ edges.
\end{restatable}

These counts follow from known results on forest
permutations~\cite{acan2016random,west1996generating}.
We provide a direct proof using holy graphs in
Appendix~\ref{sec:enumeration}.

Finally, we focus on simple $1$-intersecting arrangements of arbitrary bi-infinite curves, where disjoint pairs are allowed. We truncate the curves in such an arrangement to arcs in a disk, double the disk, and modify the two copies of each touching differently. After identifying the boundaries of the disks, we obtain a pseudocircle arrangement that has the same number of curves and at least one distinct bigon face for each original touching. Using this reduction combined with the pseudocircle-cutting theorem of Janzer, Janzer, Methuku, and Tardos~\cite[Corollary~1.11]{JJMT2025}, we obtain the following bound.

\begin{theorem}\label{thm:bi-infinite-tangencies}
Let $C$ be a simple $1$-intersecting arrangement of $n$ arbitrary bi-infinite curves. Then $t(C)=O(n^{3/2})$.
\end{theorem}

We noticed that the same upper bound also follows from the \emph{grounded} arrangement result of
Ackerman and Keszegh~\cite[Corollary~18]{ackerman2026maximum}; our contribution
here is the direct reduction to pseudocircle bigons. Together with the $\Omega(n\log n)$ construction for simple $1$-intersecting arrangements of bi-infinite $x$-monotone curves~\cite[Theorem~7]{ackerman2026maximum}, this gives $\Omega(n\log n)\leq T(n)\leq O(n^{3/2})$,
where $T(n)$ denotes the maximum number of touchings in a simple $1$-intersecting arrangement of $n$ arbitrary bi-infinite curves.

\subparagraph{Further related work.}\phantomsection
Tangency bounds have also been studied under different restrictions on the curves and their intersections. Agarwal et al.~\cite{agarwal2004lenses} proved that the touching graph of a simple pairwise-intersecting arrangement of $n$ pseudoparabolas is planar and bipartite, giving at most $2n-4$ touchings for $n\geq3$. Here pseudoparabolas are graphs of continuous functions $\mathbb R\to\mathbb R$ with at most two intersections per pair, counting a touching twice.
In another direction, Ackerman, Keszegh, and P\'alv\"olgyi~\cite{ackerman2024planarTangencies} proved an $O(n)$ tangency bound for $1$-intersecting families of $n$ curves that can be partitioned into two pairwise-disjoint subfamilies. Without the $1$-intersecting restriction, Keszegh and P\'alv\"olgyi~\cite{keszegh2023twoFamilies} determined the maximum in this two-family setting to be $\Theta(n\log n)$ for $x$-monotone curves and constructed examples with $\Omega(n^{4/3})$ tangencies for arbitrary curves. More generally, Pach, Rubin, and Tardos~\cite{pach2018crossing} established a crossing lemma for Jordan curves, showing that a superlinear number of touchings forces an asymptotically larger number of intersection points.

\subparagraph{Organization.}\phantomsection
Section~\ref{sec:non-monotone} establishes the cyclic case
of the \mainthm{}, and Section~\ref{sec:acyclic-monotonization}
proves the $x$-monotonization theorem (Theorem~\ref{thm:monotonization}).
Section~\ref{sec:x-monotone_section} characterizes and realizes
ordered touching graphs and proves Theorem~\ref{thm:characterization}, completing the acyclic case of the \mainthm{} and
establishing the sharp touching bounds (Corollary~\ref{cor:extremal-bounds}).
Section~\ref{sec:partial-touching-bound} treats arrangements
allowing disjoint pairs via a reduction to pseudocircles (Theorem~\ref{thm:bi-infinite-tangencies}).
Section~\ref{sec:discussion} discusses open problems.
The enumeration result (Proposition~\ref{prop:enumeration})
is proved in Appendix~\ref{sec:enumeration}.

\section{Cyclic touching graphs}\label{sec:non-monotone}
Throughout this section, we truncate arrangements of
$n$ bi-infinite curves to arcs in a closed topological
disk $D$, retaining all intersections and meeting
$\partial D$ only at their $2n$ distinct endpoints. %
Such a disk exists: compactifying the
plane at infinity yields a finite graph embedded in the
sphere. Removing the interior of a small disk neighborhood
of infinity that meets each incident branch exactly once
and contains no other vertex gives the disk $D$. %

By parity, two curves cross if and only if their endpoints alternate along
$\partial D$. If they do not alternate, the curves touch (or are disjoint
when disjoint pairs are allowed). Subfamilies of curves correspond to
induced subgraphs of $K_C$.

\subsection{Structure of cyclic touching graphs}\label{sec:precise-touching-bound}

We first characterize the structure of touching graphs
that contain a cycle.

\begin{lemma}\label{lem:cyclic-structure}
Let $C$ be a simple precisely $1$-intersecting arrangement
of bi-infinite curves. If $K_C$ contains a cycle, then
it consists of an odd cycle with pendant vertices,
each attached to a vertex of the cycle.
\end{lemma}

To prove Lemma~\ref{lem:cyclic-structure}, we first
establish several auxiliary lemmas. Throughout this
subsection, we fix a simple precisely $1$-intersecting arrangement $C$
of bi-infinite curves, truncated to a disk as above.
By a slight abuse of language, we refer to the curves touching a given curve as its \emph{neighbors}, identifying curves with their corresponding vertices in $K_C$.

\begin{remark}\label{rem:endpoints}
All neighbors of a curve $x$ lie on one side of $x$, since neighbors on different sides could meet only on $x$. Hence, the other side of $x$ contains no endpoint of a neighbor and exactly one endpoint of every non-neighbor. In particular, three pairwise touching curves have endpoints in cyclic order $xxyyzz$.
\end{remark}

\begin{figure}[h]
    \centering
    \nolinenumbers
     \graphicspath{{Figures/}}
    \let\makeLineNumber\relax
    \def\svgwidth{0.75\linewidth}
    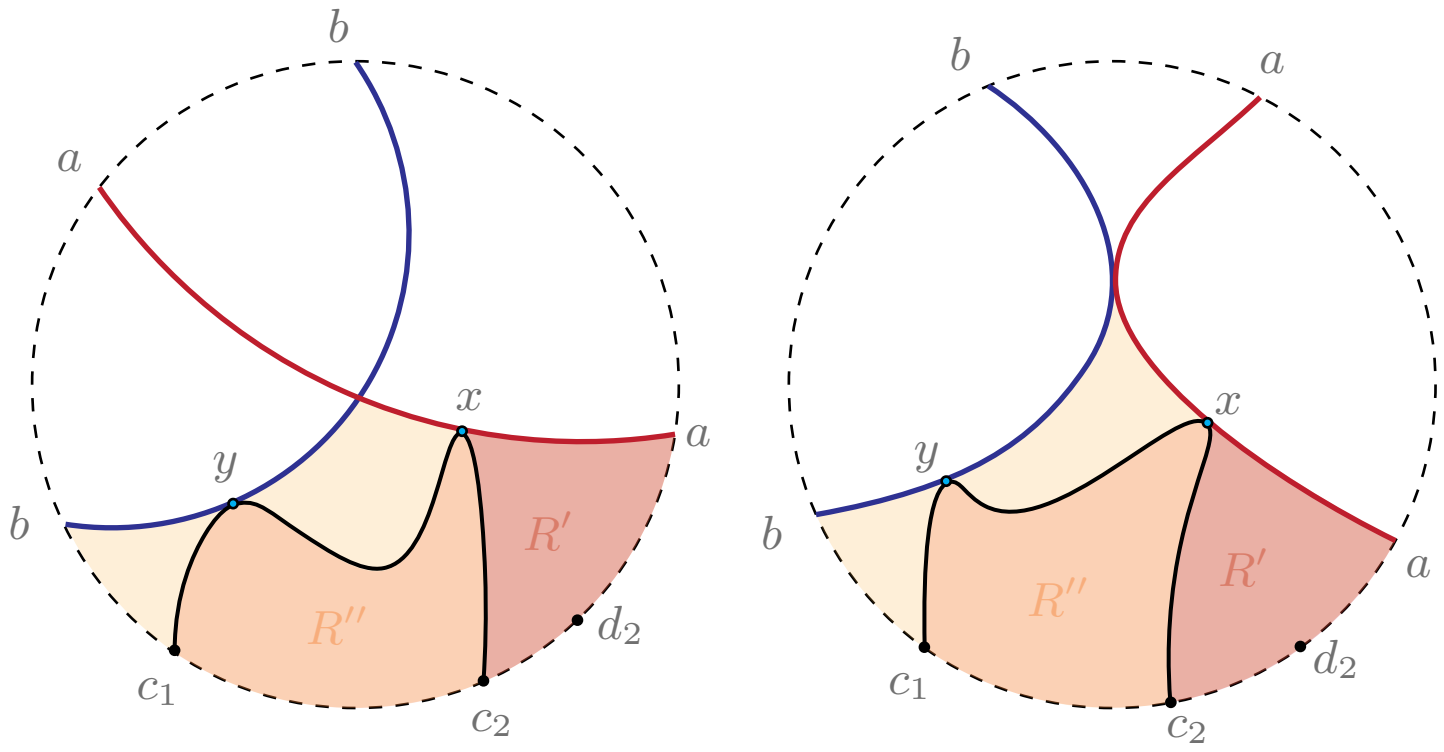
    \caption{The idea of the proof of Lemma~\ref{lem:noC4}. Left: when $a$ and $b$ cross. Right: when $a$ and $b$ touch. The colored region depicts $R$.}
    \label{fig:lemma2.2}
\end{figure}

\begin{lemma}\label{lem:noC4}
No two curves have two common neighbors in $K_C$; i.e., $K_C$ has no $4$-cycle.
\end{lemma}
\begin{proof}
Suppose $c,d$ both touch $a$ and $b$. Then $c$ and $d$ lie in the closure of the same region $R$ of $D\setminus(a\cup b)$ whose boundary meets both $a$ and $b$. See Figure~\ref{fig:lemma2.2}. Note that if $a$ and $b$ touch (resp. cross), then there are two (resp. four) possible regions like that. So $\partial R$ is an arc $\sigma\subset\partial D$ followed by an arc of $a$ and an arc of $b$ meeting at $a\cap b$.

Traverse $\sigma$ towards $a$ and rename so that the last of the four endpoints is $d_2\in d$. Let $c_1,c_2$ be the endpoints of $c$ in this order, $x=c\cap a$ and $y=c\cap b$. The points $c_1,c_2,x,y$ cut $\partial R$ into four arcs, each bounding a component of $R\setminus c$; we denote these arcs by $<xy>,<yc_1>,<c_1c_2>$ and $<c_2x>$ in order (see Figure~\ref{fig:lemma2.2}). Note that $d_2$ belongs to the arc $<c_2x>$. Let $R'$ and $R''$ be the components bounded by the arcs $<c_2x>$ and $<c_1c_2>$ and $\overline{R'}$ and $\overline{R''}$ denote the closures of these components. Then $(\overline{R'}\cup\overline{R''})\cap b\subseteq\{y\}$.

We can see that no matter if $c$ and $d$ cross or touch, the curve $d$ is restricted by $c$ to reach and touch $b$. In fact, it can only touch $b$ at $y$, which is not possible by the simplicity of the arrangement. Note that if $c$ and $d$ touch, then both endpoints of $d$ belong to $<c_2x>$ and therefore $d\subset\overline{R'}$. Indeed, a curve that does not cross $c$ must stay in the closure of a single component of $R\setminus c$; simplicity prevents it from passing through $x$ or $y$. If they cross, their endpoints alternate and since $d$ crosses $c$ once, the other endpoint of $d$ must belong to $<c_1c_2>$, therefore $d\subset\overline{R'}\cup\overline{R''}$. In either way, $d\cap b\subseteq\{y\}\subset c$.
\end{proof}

\begin{lemma}\label{lem:cycle}
Let $Z\subseteq C$ with $|Z|=k \geq 4$ induce a cycle in $K_C$.
Then $k$ is odd. Moreover, for a suitable cyclic numbering of
the endpoints of $Z$ by $\mathbb{Z}_{2k}$, the curves of $Z$
are the pairs $\{s,s+k-2\}$ with $s$ even.
\end{lemma}

\begin{figure}[h]
    \centering
    \nolinenumbers
     \graphicspath{{Figures/}}
    \let\makeLineNumber\relax
    \def\svgwidth{0.75\linewidth}
    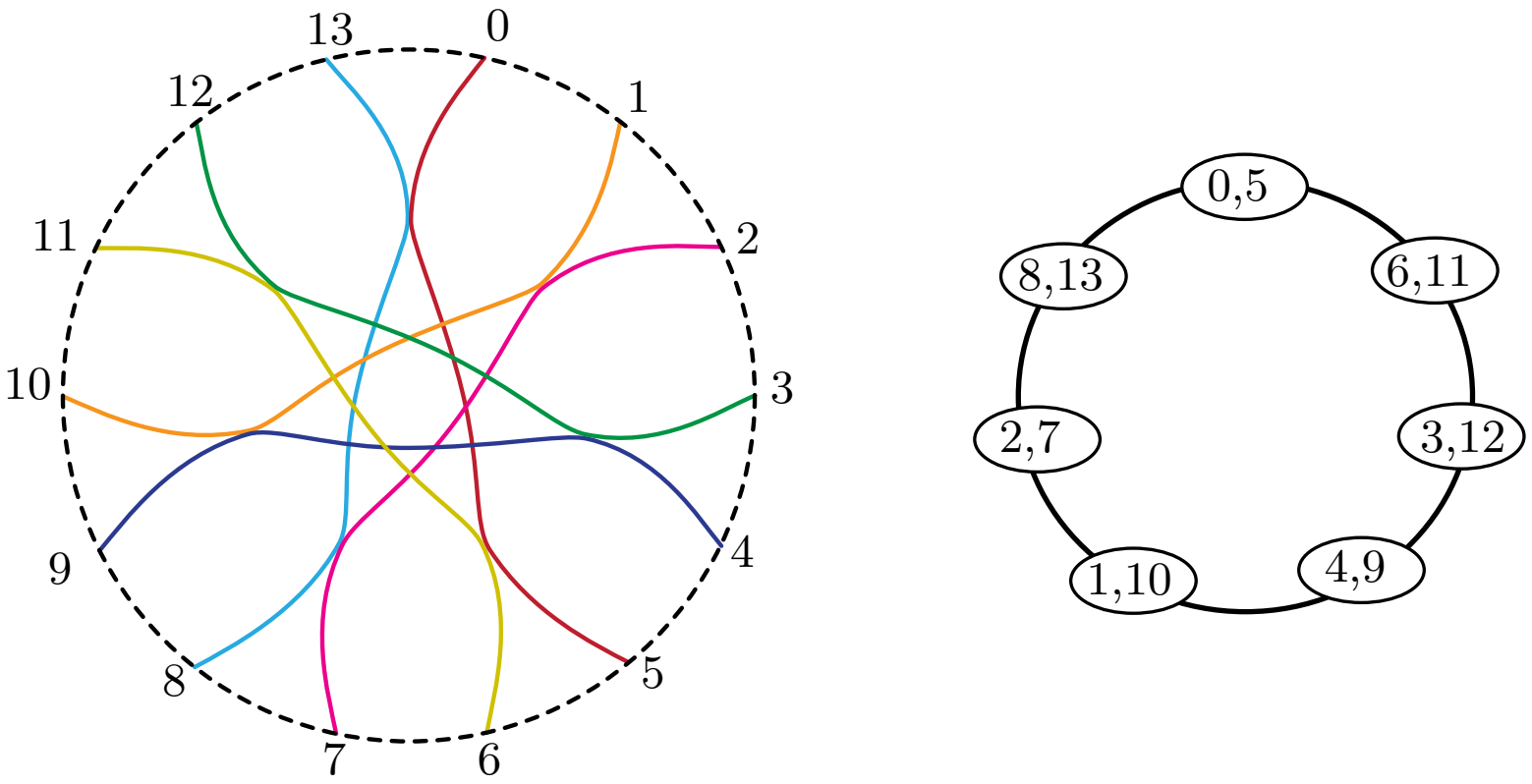
    \caption{Left: an arrangement with a $7$-cycle.
Right: the corresponding touching graph $K_C$,
with each vertex labeled by its endpoint pair
$(s,s+5)$ in $\mathbb Z_{14}$, where $s$ is even.}
    \label{fig:lemma2.3}
\end{figure}

\begin{proof}
Each curve in $Z$ has exactly two neighbors and $k-3$
non-neighbors in $Z$. By Remark~\ref{rem:endpoints},
one side of each curve therefore contains exactly
$k-3$ endpoints of the other curves.

Number the $2k$ endpoints clockwise by $\mathbb{Z}_{2k}$.
It follows that every curve has endpoints
$\{p,p+k-2\}$, with the $k-3$ endpoints on the
specified side lying between them in clockwise order.
We call $p$ the \emph{start} of the curve, denote
the corresponding curve by $l_p$, and let $S$
be the set of starts. All indices are taken modulo $2k$.

We observe that two curves $l_p$ and $l_{p+d}$
touch if and only if $d\in\{k-1,k,k+1\}$.
In other words, the only possible neighbors of $l_p$
start at $p+k-1$, $p+k$, or $p+k+1$.
Since every curve has exactly two neighbors,
exactly two of these three positions must be starts.

\begin{claim}
  $l_x$ and $l_{x+k}$ cannot both
exist, i.e., only one of $x$ and $x+k$ can belong to $S$.
\end{claim}
\begin{claimproof} Suppose otherwise. These two curves touch since their endpoints do not alternate along \(\partial D\).
So each has one additional neighbor. By symmetry, we may assume that the second
neighbor of $l_x$ is $l_{x+k-1}$. Since $x+k-1$ is already a start, $x+1$ cannot
be a start: otherwise, $l_{x+1}$ would have $x+k-1$ as its other endpoint.
Thus, the second neighbor of $l_{x+k}$ must be $l_{x-1}$.

Now consider $l_{x-1}$. Its possible neighbors
start at $x+k-2$, $x+k-1$, and $x+k$.
The first is already an endpoint of $l_x$
and hence cannot be a start. Therefore,
$l_{x-1}$ must touch both $l_{x+k-1}$ and
$l_{x+k}$. But these are also the two neighbors of $l_x$. This contradicts Lemma~\ref{lem:noC4}.

We conclude that $x\in S\Longrightarrow x+k\notin S$. This finishes the proof of the claim.
\end{claimproof}

Consequently, the two neighbors of every $l_x$
must be $l_{x+k-1}$ and $l_{x+k+1}$
and both $x+k-1$ and $x+k+1$
belong to $S$; see Figure~\ref{fig:lemma2.3} for an illustration.

We now show that $x+2\in S$ whenever $x\in S$.
Since $x+k-1$ is a start, $x+1$ cannot be a start,
as its other endpoint would be $x+k-1$.
On the other hand, the possible neighbors of
$l_{x+k+1}$ start at $x$, $x+1$, and $x+2$.
The middle position is excluded, and the first
is occupied by $l_x$. Since $l_{x+k+1}$
has exactly two neighbors, $x+2$ must be a start.

Thus, starting from any element of $S$, every
second position around the boundary is also
a start. As there are exactly $k$ curves, $S$
is one of the two parity classes of
$\mathbb{Z}_{2k}$. After a suitable cyclic
renumbering, we obtain $S=\{0,2,\ldots,2k-2\}$.

Finally, since $x+k$ cannot be a start whenever
$x$ is a start, $k$ must be odd.
\end{proof}

\begin{lemma}\label{lem:dom}
If $Z\subseteq C$ induces a cycle in $K_C$, then every $w\notin Z$ touches a curve of $Z$.
\end{lemma}
\begin{proof}
For $|Z|=3$, the endpoints read $xxyyzz$, and crossing all three curves would require an endpoint between each equal pair. For $k=|Z|\ge4$, use Lemma~\ref{lem:cycle}: If $w$ crossed every curve of $Z$, it would split the endpoints of $Z$ into two intervals, each containing one endpoint of every curve. One of them would be $\{p,\dots,p+k-1\}$, which contains both $s$ and $s+k-2$ for the even $s\in\{p,p+1\}$. This leads to a contradiction and finishes the proof.
\end{proof}

\begin{lemma}\label{lem:bowtie}
No five curves induce in $K_C$ two triangles $vxy$ and $vzu$ sharing only $v$.
\end{lemma}
\begin{proof}
Both $z$ and $u$ cross $x$ and $y$, since otherwise we have a $4$-cycle in $K_C$ which contradicts Lemma~\ref{lem:noC4}. Therefore, the endpoints of $x,y,z,u$ read $x\,z\,u\,x\,y\,u\,z\,y$. By Remark~\ref{rem:endpoints} for $x$ and $y$, the endpoints of $v$ lie either between the second $x$ and the first $y$, or between the second $y$ and the first $x$. In the first case $u$ separates $v$ from $z$; in the second, $z$ separates $v$ from $u$. Both contradict Remark~\ref{rem:endpoints}.
\end{proof}

\begin{proof}[Proof of Lemma~\ref{lem:cyclic-structure}]
Let $Z=z_1\cdots z_k$ be a shortest cycle of $K_C$,
with indices modulo $k$. It is induced, so $k$
is odd by Lemma~\ref{lem:cycle} if $k\geq4$. We show that every $w\notin Z$ has exactly one neighbor
in $Z$, and that no two curves outside $Z$ touch.
By Lemma~\ref{lem:dom}, $w$ has a neighbor in $Z$, and for $k=3$ it has only one by Lemma~\ref{lem:noC4}. Let $k\ge5$. By Lemma~\ref{lem:noC4}, $w$ is not adjacent to both $z_i$ and $z_{i+2}$. It is not adjacent to both $z_i$ and $z_{i+1}$ either: Lemma~\ref{lem:dom} for the triangle $wz_iz_{i+1}$ would force $w$ to touch $z_{i+3}$, and $z_{i+1},z_{i+3}$ are at distance $2$.

So if $w$ has $m\ge2$ neighbors, they cut $Z$ into paths of lengths $\ell_j\ge3$, each forming with $w$ an induced cycle of length $\ell_j+2$. Every $\ell_j$ is odd (Lemma~\ref{lem:cycle}). Since $\sum\ell_j=k$ is odd, $m\ge3$. For consecutive neighbors $q_1,q_2,q_3$, the curve preceding $q_3$ on the path from $q_2$ to $q_3$ has no neighbor on the cycle formed by $w$ and the path from $q_1$ to $q_2$, contradicting Lemma~\ref{lem:dom}.

Finally, let $w,w'\notin Z$ touch, with neighbors $z,z'\in Z$.
\begin{itemize}
\item If $z\ne z'$ are adjacent, then $ww'z'z$ is a $4$-cycle.
\item If $z,z'$ are non-adjacent, the two paths $P$ of $Z$
between them give induced cycles through $w,w'$ of
lengths $|E(P)|+3$. One of these is even, since the
two path lengths sum to $k$.
\item If $z=z'$ and $k\ge5$, a curve at distance $2$ from $z$ on $Z$ has no neighbor in the triangle $wzw'$.
\item If $z=z'$ and $k=3$, Lemma~\ref{lem:bowtie} applies.
\end{itemize}
In every case we obtain a contradiction to one of the preceding lemmas. Hence $K_C$ consists of $Z$ together with pendant vertices, each attached to a vertex of $Z$.
\end{proof}

\subsection{
 Realizing cyclic touching graphs  }\label{sec:cyclic-realization}

\begin{figure}[h]
    \centering
    \nolinenumbers
     \graphicspath{{Figures/}}
    \let\makeLineNumber\relax
    \def\svgwidth{0.82\linewidth}
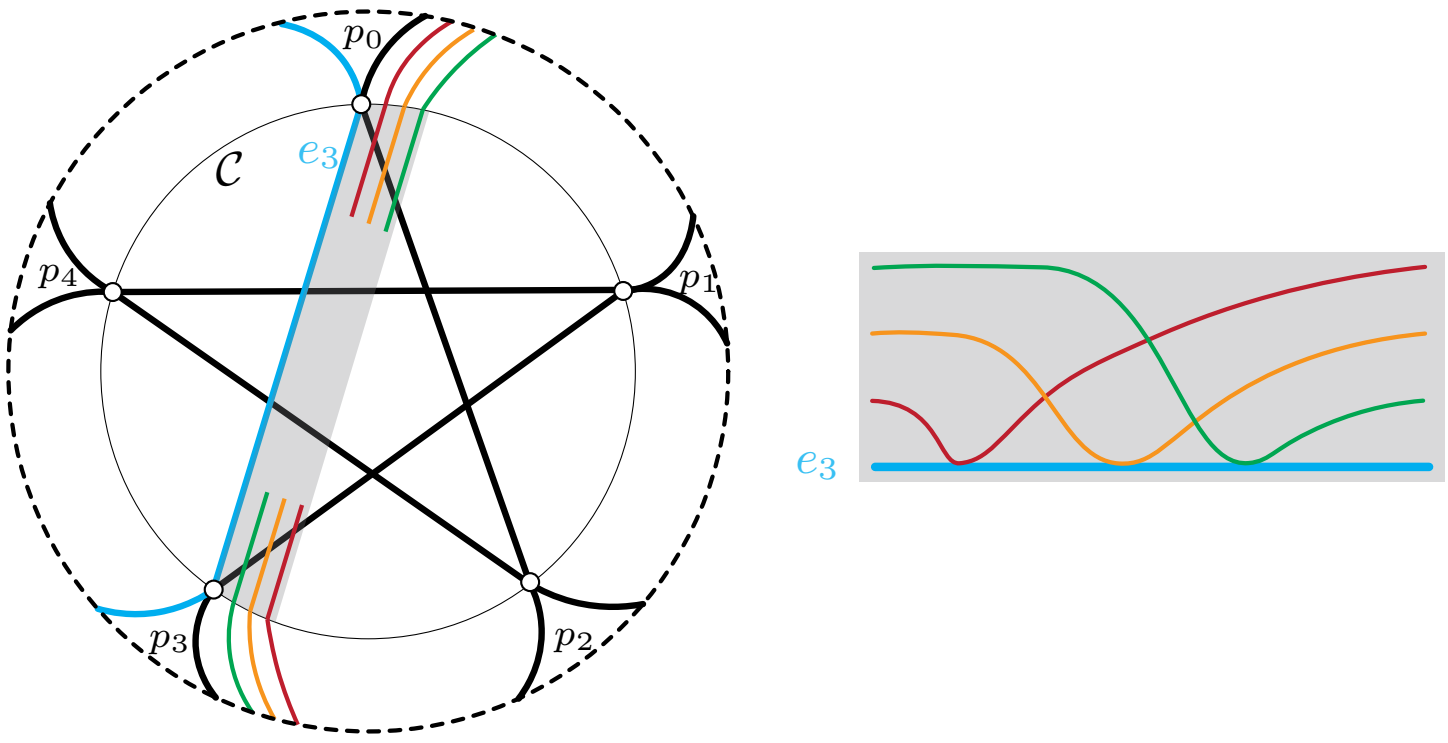
\caption{The construction described in Lemma~\ref{lem:realize-cyclic}. Left: a pentagram and a tube around a chord toward the center of the circle. Right: the auxiliary arcs inside a tube.}
\label{fig:cyclic-realization-construction}
\end{figure}

We now prove the converse in the cyclic case of the \mainthm{}.
\begin{restatable}{lemma}{cyclerealize}\label{lem:realize-cyclic}
Let $G$ be a graph obtained from an odd cycle by
attaching pendant vertices. Then $G$ is realizable.
\end{restatable}
\begin{proof}[Proof sketch]
The construction is illustrated in
Figure~\ref{fig:cyclic-realization-construction}.
Let $k=2r+1$ be the length of the cycle in $G$.
Place $k$ equally spaced points $p_0,\ldots,p_{k-1}$ on a
circle $\mathcal C$ and draw the chords $e_j=[p_j,p_{j+r}]$,
with indices modulo $k$, forming a regular star polygon.
These chords correspond to the cycle vertices of $G$.

For each pendant vertex assigned to $e_j$, draw an auxiliary
arc in a narrow tube on the side of $e_j$ facing the center
of $\mathcal C$ (illustrated for $e_3$ in the left picture).
Inside each tube, the auxiliary arcs pairwise cross exactly
once and each touches $e_j$ (right picture).
The tubes and arcs are chosen so that each auxiliary arc
crosses every other chord and every auxiliary arc in another
tube exactly once.

Within a larger circle enclosing $\mathcal C$, extend the
arcs so that each $p_i$ becomes a touching between $e_i$
and $e_{i-r}$, without introducing further intersections.
Finally, extend all arcs to infinity without new intersections,
thus realizing $G$.
The details are given in Appendix~\ref{app:cyclic-realization}.
\end{proof}

Lemmas~\ref{lem:cyclic-structure} and~\ref{lem:realize-cyclic}
complete the characterization in the cyclic case of
the \mainthm{}.

\section{Acyclic touching graphs and $x$-monotonization}\label{sec:acyclic-monotonization}

We now consider the acyclic case. The following lemma shows that the curve endpoints can be divided into two consecutive groups, with one endpoint of every curve in each group.

\begin{lemma}\label{lem:endpoint-partition}
Let $C$ be a simple precisely $1$-intersecting arrangement of $n$ bi-infinite curves for which $K_C$ is a forest. After the reduction to arcs in a disk $D$, there are two complementary arcs of $\partial D$, each containing exactly one endpoint of every curve in its relative interior.
\end{lemma}

\begin{proof}
Number the $2n$ endpoints clockwise by $\mathbb Z_{2n}$. For each $s\in\mathbb Z_{2n}$, let
\[
 L_s=\{s,s+1,\ldots,s+n-1\},\qquad
 R_s=\{s+n,s+n+1,\ldots,s+2n-1\},
\]
where all indices are taken modulo $2n$. Let $A_s$ and $B_s$ denote the sets of curves having both endpoints in $L_s$ and $R_s$, respectively. Since $|L_s|=|R_s|=n$, we have $|A_s|=|B_s|$. Every curve in $A_s$ touches every curve in $B_s$ since their endpoints do not alternate. If $|A_s|=|B_s|\geq 2$, these curves give a $4$-cycle in $K_C$. Since $K_C$ is a forest, $|A_s|=|B_s|\leq 1$.

We want to show that there exists $s$ for which $A_s$ and $B_s$ are empty. Suppose for a contradiction that neither $A_s$ nor $B_s$ is empty for any $s$. Write $A_s=\{a_s\}$ and $B_s=\{b_s\}$. Thus $a_s$ and $b_s$ are adjacent in $K_C$ for every $s$.

When passing from $s$ to $s+1$, endpoint $s$ moves from $L_s$ to $R_{s+1}$ and endpoint $s+n$ moves from $R_s$ to $L_{s+1}$. At most one of $a_s$ and $b_s$ can change. Indeed, if both changed, the two moved endpoints would belong to $a_s$ and $b_s$, respectively. Both of these curves would then have one endpoint in each new set, while the endpoints of every other curve would retain their membership. This would give $A_{s+1}=B_{s+1}=\emptyset$, a contradiction.

Therefore, when passing from $s$ to $s+1$, at most one of $a_s$ and $b_s$ can change. Fix a proper two-colouring of the forest $K_C$. Since $a_s$ and $b_s$ are adjacent, they have different colours. As at least one of them stays fixed at each step, the colour of $a_s$ is the same as the colour of $a_{s+1}$. However, after $n$ steps the two endpoint sets exchange roles, so $a_{s+n}=b_s$, contradicting the fact that $a_s$ and $b_s$ have different colours. Hence there exists an $s$ with $A_s=B_s=\emptyset$. Choose the two ends of the complementary boundary arcs in the gaps separating $L_s$ and $R_s$.
\end{proof}

\begin{proof}[Proof of Theorem~\ref{thm:monotonization}]
Necessity follows from the forest property of Ackerman and Keszegh~\cite[Section~4]{ackerman2026maximum}, since a homeomorphism preserves all touching and crossing pairs.

For sufficiency, suppose $K_C$ is a forest. Choose the topological disk $D$ as described at the beginning of Section~\ref{sec:non-monotone}, and let $L$ and $R$ be the complementary boundary arcs supplied by Lemma~\ref{lem:endpoint-partition}. Orient every curve from its endpoint in $L$ towards its endpoint in $R$. Subdividing the curves at their intersections and endpoints yields a directed plane graph $H$. Label the curves $1,\ldots,n$ by the clockwise order of their endpoints in $L$.

\begin{claim}
The graph $H$ is acyclic.
\end{claim}
\begin{claimproof}
The argument is based on the proof of the Sweeping Lemma~\cite[Lemma~1]{felsner2001sweeps}:
Suppose otherwise and choose a simple directed cycle $Q$
enclosing the fewest faces of $H$. No unused edge incident
to a vertex of $Q$ enters its interior: otherwise, since
all curve endpoints lie on $\partial D$, the corresponding
curve contains a directed subpath joining two vertices of
$Q$ through its interior. Together with the appropriate
directed subpath of $Q$, it forms a directed cycle enclosing
fewer faces, a contradiction. In fact, this implies that $Q$ bounds a single face of $H$.

For two intersecting curves $i<j$, denote their incoming and
outgoing branches by $i^-,i^+$ and $j^-,j^+$, respectively.
Their clockwise cyclic order agrees with that of their
endpoints on $\partial D$: it is $i^-,j^-,i^+,j^+$ at a
crossing and $i^-,j^-,j^+,i^+$ at a touching; see Figure~\ref{fig:acyclicH}.

\begin{figure}[ht]
    \centering
    \nolinenumbers
     \graphicspath{{Figures/}}
    \let\makeLineNumber\relax
    \def\svgwidth{0.55\linewidth}
    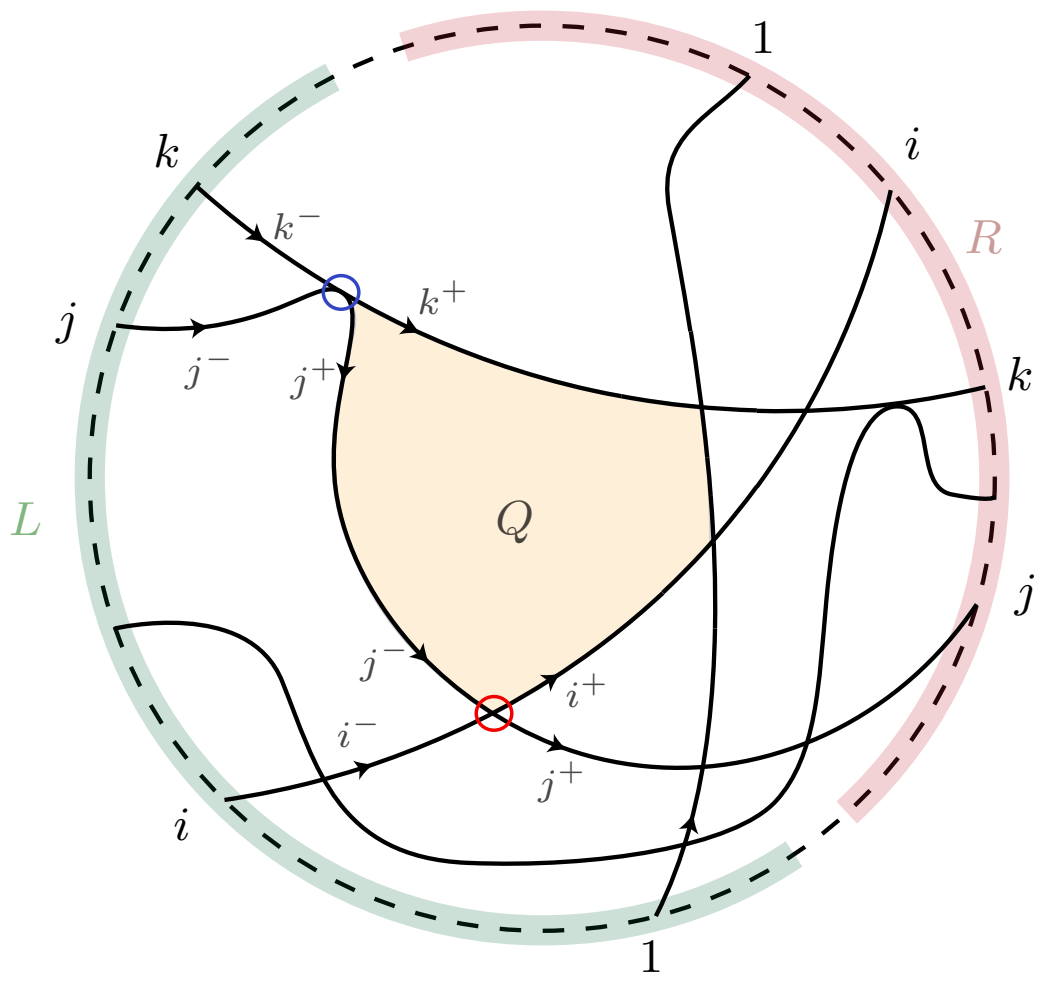
    \caption{Possible cyclic orders at the vertices of $Q$ (proof of Theorem~\ref{thm:monotonization}). Note that $1< i< j < k$.}
    \label{fig:acyclicH}
\end{figure}

Since $Q$ bounds a face, its incoming and outgoing branches
at each vertex bound an empty interior sector.
Consequently, $Q$ cannot switch curves at a touching and
must switch at a crossing. If $Q$ is clockwise, its outgoing
branch immediately precedes its incoming branch in clockwise
order, so every switch is from $i$ to $j$ with $i<j$.
Similarly, every switch decreases the curve label if $Q$
is counterclockwise. Since each curve is a simple arc,
$Q$ must switch curves at least once and therefore cannot
return to its starting curve, a contradiction.
\end{claimproof}

Since $L$ and $R$ are complementary boundary arcs, we can
add a common source $s$ and sink $t$ outside $D$, joining
$s$ to every endpoint in $L$ and every endpoint in $R$ to
$t$ without crossings, and add the edge $st$ on the outer face.
The resulting graph is a \emph{plane $st$-graph} and hence admits
an embedding-preserving upward planar drawing~
\cite{dibattista1988algorithms,hutton1996upward},
whose edges become strictly $x$-monotone upon rotation. %

Now choose two vertical lines sufficiently close to $s$ and $t$, respectively, so that all vertices other than $s$ and $t$ lie strictly between the lines. Each curve, extended along its two auxiliary fan edges, meets each line exactly once. Retain the portions between the lines, discard the auxiliary edge $st$, and continue each retained curve by horizontal rays. All resulting curves are bi-infinite and $x$-monotone, and no new intersection is introduced. Their finite intersection vertices have the original cyclic orders of incident branches, with the original pairing of branches into curves. Moreover, their ends occur in the same cyclic order as the endpoints on $\partial D$: the drawing preserves the embedding of the two fans and the edge $st$ on the outer face fixes the gap in each fan order.

Since the two arrangements have the same rotations at all intersections and the same cyclic order of ends, compactifying by a point at infinity, both arrangements become connected sphere embeddings of the same graph with the same rotation system, so they are equivalent by a homeomorphism of the plane, which gives the desired $x$-monotone arrangement.
\end{proof}

\section{Characterizing acyclic touching graphs}
\label{sec:x-monotone_section}

By Theorem~\ref{thm:monotonization}, to complete the acyclic
case of the \mainthm{}, it suffices to characterize the touching
graphs of arrangements of bi-infinite $x$-monotone curves.
To this end, we use the initial vertical order of the curves
to characterize and realize their ordered touching graphs.
The following normalization allows us to assume that every
curve is defined on all of $\mathbb R$. Its proof is deferred
to Appendix~\ref{app:normalization}.

\begin{restatable}{lemma}{normalize}\label{lem:normalization}
Every simple precisely $1$-intersecting arrangement
of bi-infinite $x$-monotone curves can be mapped by
a homeomorphism of the plane to an arrangement
in which every vertical line intersects each
curve exactly once.
\end{restatable}

Throughout this section, we label the curves $1,\ldots,n$
from bottom to top sufficiently far to the left. We write
$i\sim j$ if curves $i,j$ touch and $i\nsim j$ if they cross.
Crossings reverse their relative vertical order, while touchings
preserve it. We draw the vertices of $K_C$ on a horizontal line
in increasing order, with edges represented by arcs; see
Figure~\ref{fig:wiring-diagram}.

\subsection{Structure of holy graphs}\label{sec:structure}

We first establish some structural properties of holy graphs
that will be useful in their geometric realization. Recall
the three conditions (H1)--(H3) defining holy graphs (Section~\ref{sec:introduction}).

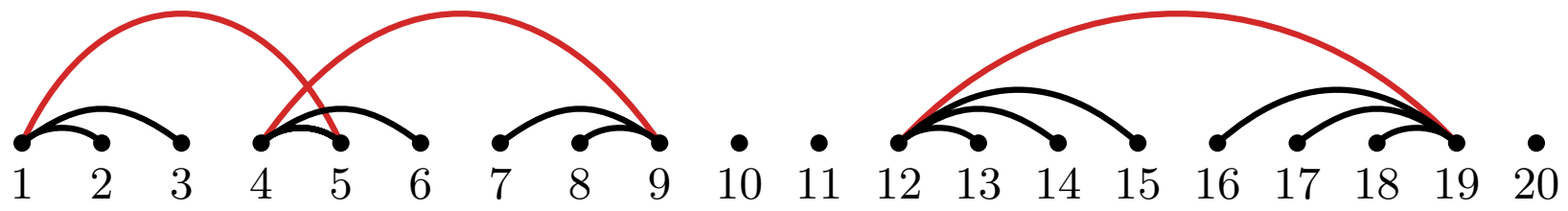
\begin{figure}[ht]
    \centering
    \begin{tikzpicture}[
    x=0.55cm,
    y=0.7cm,
    line cap=round,
    line join=round,
    every node/.style={font=\small}
]

\foreach \x/\lab in {2/1,3/2,4/{3},5/{$4$},6/{$5$},7/{6},8/{7},9/{$8$},10/{$9$},11/{10},12/{11},13/{$12$},14/{$13$},15/{14},16/{15},17/{16},18/{17},19/{18},20/{19},21/20}
  \node[black] at (\x,8.4) {\lab};

\draw[redcurve, line width=1.2pt]
  (2,8.8) .. controls (3,10.5) and (5,10.5) .. (6,8.8)
  (5,8.8) .. controls (6.5,10.5) and (8.5,10.5) .. (10,8.8)
   (13,8.8) .. controls (15,10.5) and (18,10.5) .. (20,8.8);

  \draw[black, line width=1.2pt]
 (5,8.8) .. controls (5.25,9) and (5.75,9) .. (6,8.8)
(9,8.8) .. controls (9.25,9) and (9.75,9) .. (10,8.8)
(20,8.8) .. controls (19.75,9) and (19.25,9) .. (19,8.8)
        (20,8.8) .. controls (19.25,9.25) and (18.75,9.25) .. (18,8.8)
        (20,8.8) .. controls (19,9.5) and (18,9.5) .. (17,8.8)
       (13,8.8) .. controls (13.75,9.25) and (14.25,9.25) .. (15,8.8)
        (13,8.8) .. controls (14,9.5) and (15,9.5) .. (16,8.8)
           (13,8.8) .. controls (13.25,9) and (13.75,9) .. (14,8.8)

           (2,8.8) .. controls (2.75,9.25) and (3.25,9.25) .. (4,8.8)
           (2,8.8) .. controls (2.25,9) and (2.75,9) .. (3,8.8)

           (8,8.8) .. controls (8.75,9.25) and (9.25,9.25) .. (10,8.8)
           (5,8.8) .. controls (5.75,9.25) and (6.25,9.25) .. (7,8.8)
           (5,8.8) .. controls (5.25,9) and (5.75,9) .. (6,8.8);

\foreach \x in {2,3,4,5,6,7,8,9,10,11,12,13,14,15,16,17,18,19,20,21}
  \fill[black] (\x,8.8) circle (1.7pt);

\end{tikzpicture}
    \caption{The component types in Remark~\ref{remark:connected-components}; maximal edges are shown in red.}
    \label{fig:components}
\end{figure}

For $i<j$, we say that the edge $(i,j)$ is a \emphdef{forward edge} at $i$ and a \emphdef{backward edge} at $j$. Thus (H2) states that no vertex has both a forward and a backward edge. An edge $(k,\ell)$ \emphdef{contains} an edge $(i,j)$ if $k\leq i<j\leq\ell$, and contains it \emphdef{strictly} if $k<i<j<\ell$; in this language, (H3) states that no edge strictly contains another. An edge is \emphdef{maximal} if no other edge contains it. For example, the maximal edges in Figure~\ref{fig:components} are $(1,5)$, $(4,9)$ and $(12,19)$. A connected component \emphdef{covers} the interval $[a,b]$ if its vertex set is $\{a,a+1,\ldots,b\}$.

\begin{restatable}{lemma}{holystructure}\label{thm:holy-structure}
Let $G$ be a holy graph on $[n]$.
\begin{enumerate}
    \item[(i)] If $i<j<k<m$ and $(i,k)$ and $(j,m)$ are edges, then $k=j+1$ and $(j,k)$ is an edge.
    \item[(ii)] If $i<j<k<m$ and $(i,m)$ and $(j,m)$ are edges, then $(k,m)$ is an edge. Symmetrically, if $(i,m)$ and $(i,k)$ are edges, then $(i,j)$ is an edge.
    \item[(iii)] Every connected component $F$ of $G$ covers an interval and is a caterpillar. More precisely, if $F$ has an edge and its maximal edges are $(a_1,b_1),\ldots,(a_p,b_p)$ with $a_1<\cdots<a_p$, then $a_{q+1}=b_q-1$ and $(a_{q+1},b_q)$ is an edge for $1\leq q<p$; the endpoints of the maximal edges induce the path $a_1b_1a_2b_2\cdots a_pb_p$; and every other vertex of $F$ is a leaf adjacent to a vertex of this path. In particular, $G$ is a forest.
\end{enumerate}
\end{restatable}

The proof is deferred to Appendix~\ref{app:Lemma17}.

\begin{remark}\label{remark:connected-components}
By Lemma~\ref{thm:holy-structure}(iii), every connected component of a holy graph is an isolated vertex, has a single maximal edge, or has at least two maximal edges in which consecutive ones overlap. Figure~\ref{fig:components} depicts the three possibilities.
\end{remark}

\subsection{Realization of holy graphs}\label{sec:characterization}

To prove Theorem~\ref{thm:characterization}, we first
show that connected holy graphs are realizable.
By Remark~\ref{remark:connected-components}, a nontrivial
connected holy graph either has a single maximal edge
or has several consecutive overlapping maximal edges.

\begin{lemma}\label{lem:component3}
Every connected holy graph on $[n]$ is realizable as an ordered
touching graph of bi-infinite $x$-monotone curves.
Moreover, if $(i,n)$ is its last maximal edge, the realization
can begin with a segment $S$ containing precisely the touchings
of $i$ and $n$ with their interior neighbors and the crossings
within each of these two neighbor blocks.
\end{lemma}

\begin{proof}
The case $n=1$ is immediate. For $n>1$, let $H$ be a connected holy graph with $k$ maximal edges $(i_1,j_1),\ldots,(i_k,j_k)$, where $i_1=1$, $j_k=n$.  By
Lemma~\ref{thm:holy-structure}(ii)--(iii), $i_{r+1}=j_r-1$ for $1\leq r<k$, and the interior neighbors
of their endpoints form consecutive blocks.

For a block $L$, write $\bar L$ for its reverse.

We use two elementary operations:
\emph{exchanging adjacent blocks} by crossing every
pair of curves from different blocks once, and
\emph{reversing a block next to a curve} $u$ by
successively bringing its curves to touch $u$,
starting with the closest one.
The latter realizes
all crossings within the block and all its touchings with $u$. Note that a block might be empty.

We proceed by induction on $k$.
For $k=1$, let $L$ and $R$ be the interior neighbor blocks
of $1$ and $n$, respectively.
In segment $S$, reverse $L$ next to $1$ and $R$ next to $n$.
Then exchange $\bar L$ and $\bar R$, move $1$ above $\bar R$
and $n$ below $\bar L$ by crossings, and make $1$ and $n$ touch.
This transforms $(1,L,R,n)$ into $(\bar R,1,n,\bar L)$,
realizing exactly the required intersections and satisfying
the condition on $S$ (Figure~\ref{fig:one-maximal-edge}).

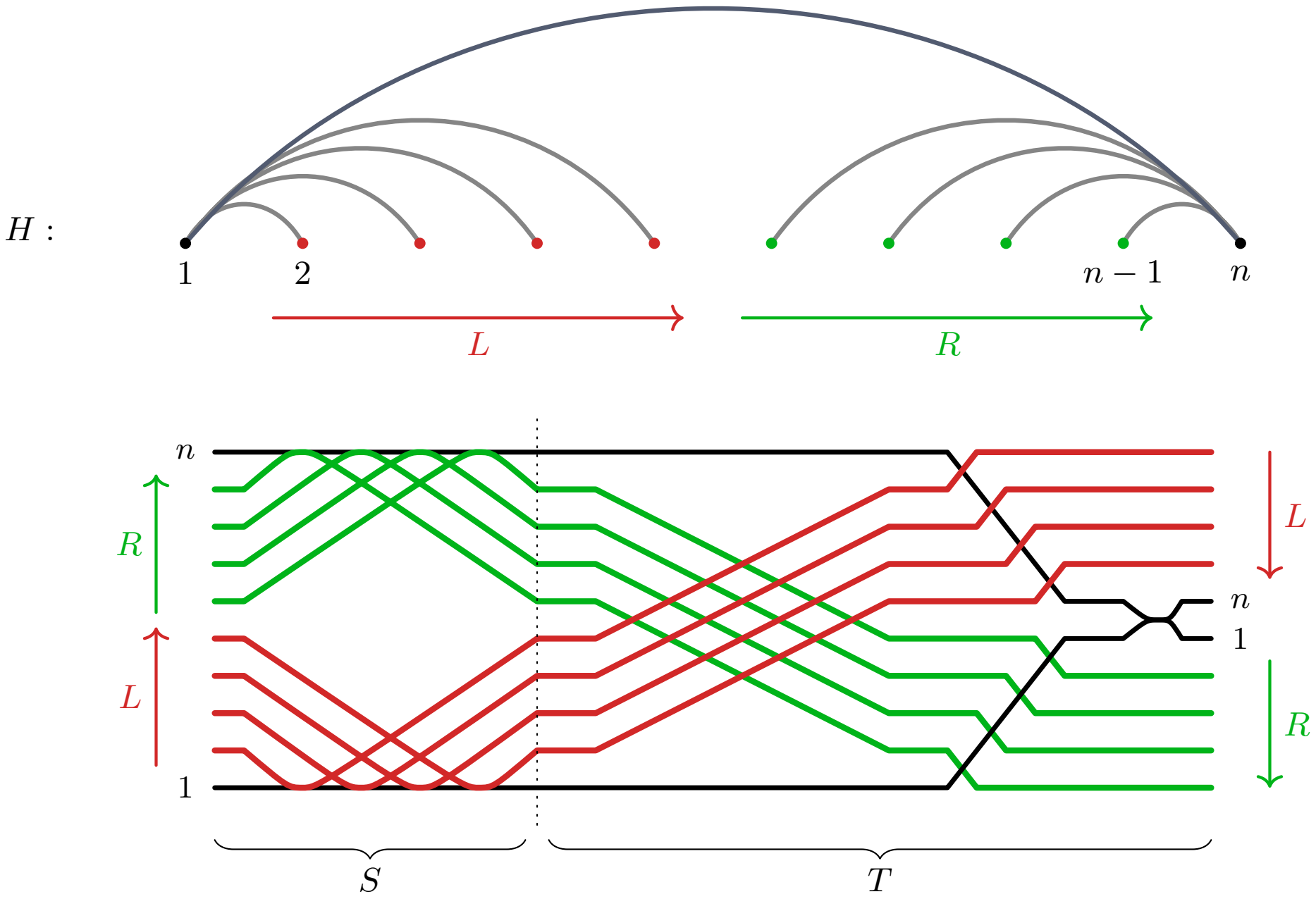
\begin{figure}[ht]
    \hspace{-1cm}
    \begingroup
\definecolor{maxedge}{HTML}{525B70}
\definecolor{otheredge}{HTML}{858585}

\begin{tikzpicture}[
    x=0.55cm,
    y=0.7cm,
    line cap=round,
    line join=round,
    every node/.style={font=\small}
]

\node[left] at (0,9) {$H:$};

\foreach \x/\lab in {2/1,4/2,6/{},8/{},10/{},12/{},14/{},16/{},18/{$n-1$},20/$n$}
  \node[black] at (\x,8.4) {\lab};

\draw[otheredge, line width=1.2pt]
  (2,8.8) .. controls (2.5,9.5) and (3.5,9.5) .. (4,8.8)
  (2,8.8) .. controls (3,10) and (5,10) .. (6,8.8)
  (2,8.8) .. controls (3.5,10.5) and (6.5,10.5) .. (8,8.8)
  (2,8.8) .. controls (4,11) and (8,11) .. (10,8.8);

\draw[otheredge, line width=1.2pt]
  (20,8.8) .. controls (18,11) and (14,11) .. (12,8.8)
  (20,8.8) .. controls (18.5,10.5) and (15.5,10.5) .. (14,8.8)
  (20,8.8) .. controls (19,10) and (17,10) .. (16,8.8)
  (20,8.8) .. controls (19.5,9.5) and (18.5,9.5) .. (18,8.8);

\draw[maxedge, line width=1.2pt]
  (2,8.8) .. controls (6.5,13) and (15.5,13) .. (20,8.8);

\foreach \x in {2,20}
  \fill[black] (\x,8.8) circle (1.5pt);

\foreach \x in {4,6,8,10}
  \fill[redcurve] (\x,8.8) circle (1.5pt);

\foreach \x in {12,14,16,18}
  \fill[greencurve] (\x,8.8) circle (1.5pt);

\draw[->, thick, redcurve]
  (3.5,7.8) -- (10.5,7.8) node[midway,below] {$L$};

\draw[->, thick, greencurve]
  (11.5,7.8) -- (18.5,7.8) node[midway,below] {$R$};

\begin{scope}[shift={(2,0)}]

\draw[black, line width=1.3pt]
  (0.5,6) -- (13,6) -- (15,4) -- (16,4)
  .. controls (16.4,3.75) .. (16.6,3.75)
  .. controls (16.8,3.75) .. (17,4) -- (17.5,4);

\draw[greencurve, line width=1.6pt]
  (.5,5.5) -- (1,5.5)
  .. controls (1.75,6) .. (2,6)
  .. controls (2.25,6) .. (6,4)
  -- (7,4) -- (12,2) -- (13,2)
  -- (13.5,1.5) -- (17.5,1.5);

\draw[greencurve, line width=1.6pt]
  (.5,5) -- (1,5)
  .. controls (2.75,6) .. (3,6)
  .. controls (3.25,6) .. (6,4.5)
  -- (7,4.5) -- (12,2.5) -- (13.5,2.5)
  -- (14,2) -- (17.5,2);

\draw[greencurve, line width=1.6pt]
  (0.5,4.5) -- (1,4.5)
  .. controls (3.75,6) .. (4,6)
  .. controls (4.25,6) .. (6,5)
  -- (7,5) -- (12,3) -- (14,3)
  -- (14.5,2.5) -- (17.5,2.5);

\draw[greencurve, line width=1.6pt]
  (0.5,4) -- (1,4)
  .. controls (4.75,6) .. (5,6)
  .. controls (5.25,6) .. (6,5.5)
  -- (7,5.5) -- (12,3.5) -- (14.5,3.5)
  -- (15,3) -- (17.5,3);

\draw[black, line width=1.3pt]
  (.5,1.5) -- (13,1.5) -- (15,3.5) -- (16,3.5)
  .. controls (16.4,3.75) .. (16.6,3.75)
  .. controls (16.8,3.75) .. (17,3.5) -- (17.5,3.5);

\draw[redcurve, line width=1.6pt]
  (0.5,2) -- (1,2)
  .. controls (1.75,1.5) .. (2,1.5)
  .. controls (2.25,1.5) .. (6,3.5)
  -- (7,3.5) -- (12,5.5) -- (13,5.5)
  -- (13.5,6) -- (17.5,6);

\draw[redcurve, line width=1.6pt]
  (0.5,2.5) -- (1,2.5)
  .. controls (2.75,1.5) .. (3,1.5)
  .. controls (3.25,1.5) .. (6,3)
  -- (7,3) -- (12,5) -- (13.5,5)
  -- (14,5.5) -- (17.5,5.5);

\draw[redcurve, line width=1.6pt]
  (.5,3) -- (1,3)
  .. controls (3.75,1.5) .. (4,1.5)
  .. controls (4.25,1.5) .. (6,2.5)
  -- (7,2.5) -- (12,4.5) -- (14,4.5)
  -- (14.5,5) -- (17.5,5);

\draw[redcurve, line width=1.6pt]
  (0.5,3.5) -- (1,3.5)
  .. controls (4.75,1.5) .. (5,1.5)
  .. controls (5.25,1.5) .. (6,2)
  -- (7,2) -- (12,4) -- (14.5,4)
  -- (15,4.5) -- (17.5,4.5);

\draw[dotted] (6,1) -- (6,6.5);

\node at (0,6) {\footnotesize $n$};
\node at (0,1.5) {\footnotesize $1$};

\draw[->, thick, redcurve]
  (-.5,1.8) -- (-0.5,3.65) node[midway,left] {$L$};

\draw[->, thick, greencurve]
  (-0.5,3.85) -- (-0.5,5.7) node[midway,left] {$R$};

\node at (18,4) {\footnotesize $n$};
\node at (18,3.5) {\footnotesize $1$};

\draw[->, thick, redcurve]
  (18.5,6) -- (18.5,4.3) node[midway,right] {$L$};

\draw[->, thick, greencurve]
  (18.5,3.2) -- (18.5,1.5) node[midway,right] {$R$};

\draw[
    decorate,
    decoration={brace, mirror, amplitude=5pt}
]
  (0.5,0.8) -- (5.8,0.8)
  node[midway,below=4pt] {$S$};

\draw[
    decorate,
    decoration={brace, mirror, amplitude=5pt}
]
  (6.2,0.8) -- (17.5,0.8)
  node[midway,below=4pt] {$T$};

\end{scope}
\end{tikzpicture}
\endgroup
    \caption{An arrangement realizing a holy graph with a
    single maximal edge.}
    \label{fig:one-maximal-edge}
\end{figure}

For $k\geq2$, put
$a=i_{k-1}$, $b=j_{k-1}$, $c=i_k=b-1$, and $d=n$.
Deleting $X=\{b+1,\ldots,d\}$ yields a connected holy graph
$H'$ with the first $k-1$ maximal edges.
By induction, $H'$ has a realization $A_{H'}$
consisting of the required initial segment $S$
followed by a segment $T$.

Let $P=(1,\ldots,a-1)$.
Partition $(a+1,\ldots,c-1)$ into the increasing neighbor
blocks $A$ of $a$ and $B$ of $b$, and $(b+1,\ldots,d-1)$
into the neighbor blocks $U$ of $c$ and $V$ of $d$.
Thus the initial order is $(P,a,A,B,c,b,U,V,d)$.
The interior neighbor blocks of the last maximal edge
are $A,(B,c)$ in $H'$ and $(b,U),V$ in $H$.
By Lemma~\ref{thm:holy-structure}(iii), $b$ is the only
neighbor of $c$ in $H'$, and no vertex in $X$ has a
neighbor in $H'$ other than $c$.

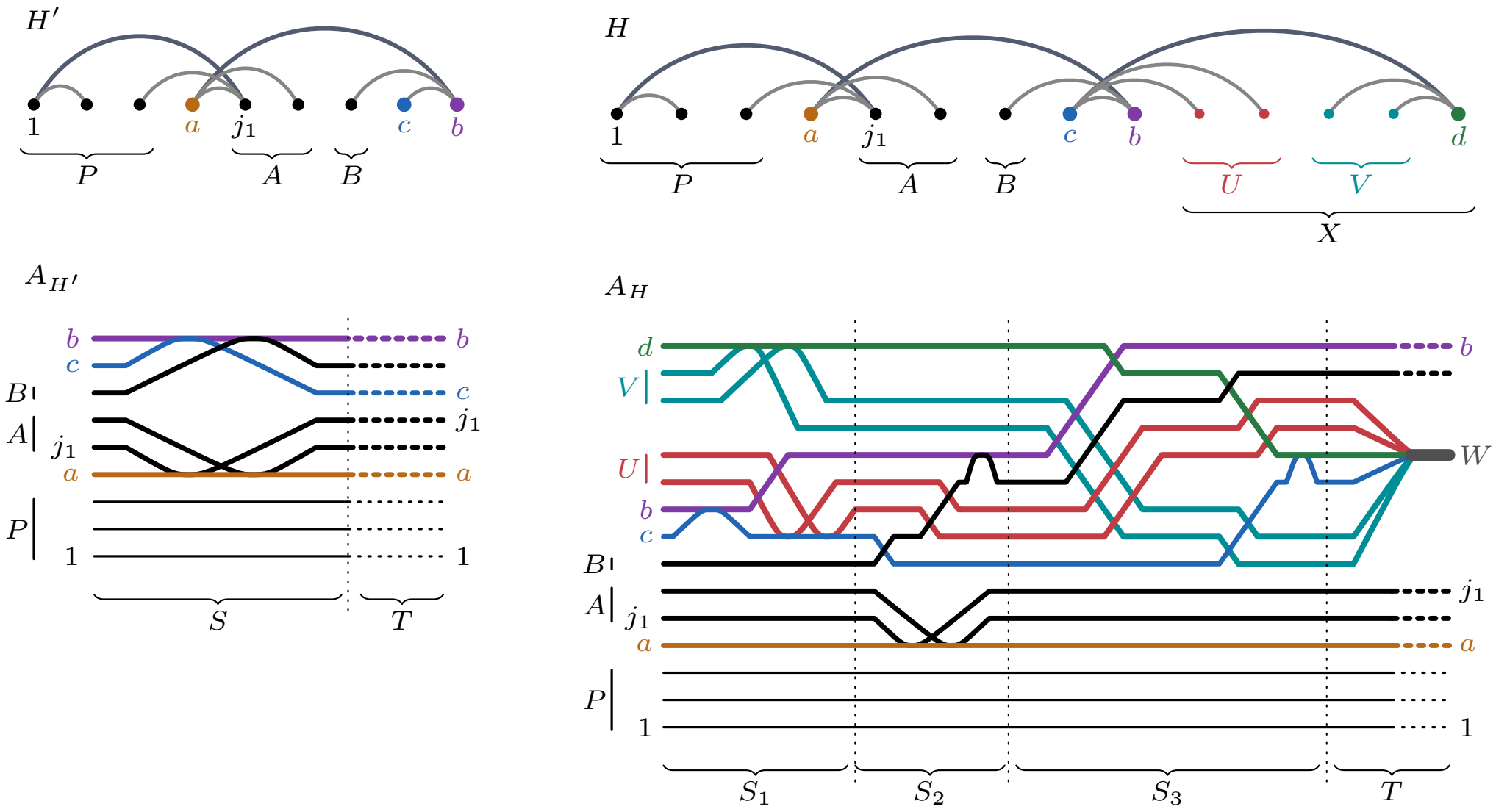
\begin{figure}[h]
    \centering
    \begingroup
\definecolor{acol}{HTML}{B66A16} %
\definecolor{bcol}{HTML}{803AA5} %
\definecolor{ccol}{HTML}{2165B5} %
\definecolor{dcol}{HTML}{287A43} %
\definecolor{ucol}{HTML}{C33C42} %
\definecolor{vcol}{HTML}{008E96} %
\definecolor{graphgray}{HTML}{505050}
\definecolor{maxedge}{HTML}{525B70}
\definecolor{otheredge}{HTML}{858585}
\tikzset{
  proof label/.style={font=\scriptsize,inner sep=1pt},
  proof brace/.style={decorate,decoration={brace,mirror,amplitude=2.5pt},thin},
  proof block/.style={line width=.6pt},
  proof stage/.style={font=\scriptsize,inner sep=1pt},
  maximal arc/.style={maxedge,line width=1.1pt},
  other arc/.style={otheredge,line width=.9pt}
}
\noindent
\begin{minipage}[t]{.34\linewidth}
\vspace{0pt}
\centering
\begin{tikzpicture}[x=.100\linewidth,y=.52cm,
    line cap=round,line join=round,every node/.style={proof label}]
\node[anchor=west] at (-.28,1.5) {$H'$};
\node[anchor=west] at (-.28,-3) {$A_{H'}$};
\foreach \p/\q/\h in {0/4/1.58,3/8/1.76}
  \draw[maximal arc] (\p,0) .. controls ({\p+.23*(\q-\p)},\h)
    and ({\q-.23*(\q-\p)},\h) .. (\q,0);
\foreach \p/\q/\h in {0/1/.43,2/4/.74,3/4/.38,3/5/.84,6/8/.78,7/8/.38}
  \draw[other arc] (\p,0) .. controls ({\p+.25*(\q-\p)},\h)
    and ({\q-.25*(\q-\p)},\h) .. (\q,0);
\foreach \x in {0,1,2,4,5,6}
  \fill[black] (\x,0) circle (1.55pt);
\foreach \x/\lab/\col in {0/1/black,3/a/acol,4/j_1/black,7/c/ccol,8/b/bcol}
  \node[text=\col] at (\x,-.38) {$\lab$};
\foreach \x/\col in {3/acol,7/ccol,8/bcol}
  \fill[\col] (\x,0) circle (1.85pt);
\draw[proof brace] (-.25,-.77)--(2.25,-.77) node[midway,below=3pt] {$P$};
\draw[proof brace] (3.75,-.77)--(5.25,-.77) node[midway,below=3pt] {$A$};
\draw[proof brace] (5.70,-.77)--(6.30,-.77) node[midway,below=3pt] {$B$};
\path (0,-2.42); %
\end{tikzpicture}

\par\smallskip
\begin{tikzpicture}[x=.120\linewidth,y=.49cm,line cap=round,line join=round,
                    every node/.style={proof label}]
  \draw[black, line width=.6pt]
  (.5,2) -- (4.5,2);
\draw[black, dotted, line width=.6pt]
  (4.5,2) -- (6,2);
  \draw[black, line width=.6pt]
  (.5,3) -- (4.5,3);
  \draw[black, dotted, line width=.6pt]
  (4.5,3) -- (6,3);
  \draw[black, line width=.6pt]
  (.5,2.5) -- (4.5,2.5);
  \draw[black, dotted, line width=.6pt]
  (4.5,2.5) -- (6,2.5);
  \draw[bcol, line width=1.5 pt]
  (0.5,6) -- (4.5,6);
  \draw[bcol, dotted, line width=1.5 pt]
  (6,6) -- (4.5,6);
  \draw[ccol, line width=1.3pt]
  (.5, 5.5) -- (1,5.5) .. controls (1.75,6) .. (2,6) .. controls (2.25,6) .. (4,5) -- (4.5,5);
  \draw[ccol, dotted, line width=1.3pt]
  (6,5) -- (4.5,5);
  \draw[black, line width=1.3pt]
  (0.5,5) -- (1,5) .. controls (2.75,6) .. (3,6) .. controls (3.25,6) .. (4,5.5) -- (4.5,5.5);
  \draw[black, dotted, line width=1.3pt]
  (6,5.5) -- (4.5,5.5);
  \draw[black, line width=1.3pt]
  (0.5,4.5) -- (1,4.5) .. controls (2.75,3.5) .. (3,3.5) .. controls (3.25,3.5) .. (4,4) -- (4.5,4);
  \draw[black, dotted, line width=1.3pt]
  (6,4) -- (4.5,4);
  \draw[black, line width=1.3pt]
  (0.5,4) -- (1,4) .. controls (1.75,3.5) .. (2,3.5) .. controls (2.25,3.5) .. (4,4.5) -- (4.5,4.5);
  \draw[black, dotted, line width=1.3pt]
  (6,4.5) -- (4.5,4.5);
  \draw[acol, line width=1.3pt]
  (0.5,3.5) -- (4.5,3.5);
  \draw[acol, dotted, line width=1.3pt]
  (6,3.5) -- (4.5,3.5);
  \draw[dotted] (4.5,1) -- (4.5,6.5);
  \foreach \y/\lab/\col in {6/b/bcol,5.5/c/ccol,4/j_1/black,3.5/a/acol,2/1/black}
    \node[text=\col,anchor=east] at (.34,\y) {$\lab$};
  \draw[proof block] (-.45,1.95)--(-.45,3.05)
  node[midway,left] {$P$};
  \foreach \y/\lab/\col in {6/b/bcol,5/c/ccol,4.5/j_1/black,3.5/a/acol,2/1/black}
    \node[text=\col,anchor=west] at (6.12,\y) {$\lab$};
  \draw[proof block] (-.45,3.94)--(-.45,4.56) node[midway,left] {$A$};
  \draw[proof block] (-.45,4.90)--(-.45,5.10) node[midway,left] {$B$};
  \draw[proof brace] (.5,1.3)--(4.4,1.3) node[midway,below=3pt] {$S$};
  \draw[proof brace] (4.7,1.3)--(6,1.3) node[midway,below=3pt] {$T$};
\end{tikzpicture}
\end{minipage}\hfill%
\begin{minipage}[t]{.64\linewidth}
\vspace{0pt}
\centering
\begin{tikzpicture}[x=.065\linewidth,y=.52cm,
    line cap=round,line join=round,every node/.style={proof label}]
\node[anchor=west] at (-.28,1.5) {$H$};
\node[anchor=west] at (-.28,-3) {$A_H$};
\foreach \p/\q/\h in {0/4/1.58,3/8/1.76,7/13/1.92}
  \draw[maximal arc] (\p,0) .. controls ({\p+.23*(\q-\p)},\h)
    and ({\q-.23*(\q-\p)},\h) .. (\q,0);
\foreach \p/\q/\h in {0/1/.43,2/4/.74,3/4/.38,3/5/.84,6/8/.78,7/8/.38,7/9/.78,7/10/1.14,11/13/.78,12/13/.38}
  \draw[other arc] (\p,0) .. controls ({\p+.25*(\q-\p)},\h)
    and ({\q-.25*(\q-\p)},\h) .. (\q,0);
\foreach \x in {0,1,2,4,5,6}
  \fill[black] (\x,0) circle (1.55pt);
\foreach \x/\lab/\col in {0/1/black,3/a/acol,4/j_1/black,7/c/ccol,8/b/bcol,13/d/dcol}
  \node[text=\col] at (\x,-.38) {$\lab$};
\foreach \x/\col in {3/acol,7/ccol,8/bcol,13/dcol}
  \fill[\col] (\x,0) circle (1.85pt);
\foreach \x in {9,10} \fill[ucol] (\x,0) circle (1.3pt);
\foreach \x in {11,12} \fill[vcol] (\x,0) circle (1.3pt);
\draw[proof brace] (-.25,-.77)--(2.25,-.77) node[midway,below=3pt] {$P$};

\draw[proof brace] (3.75,-.77)--(5.25,-.77) node[midway,below=3pt] {$A$};
\draw[proof brace] (5.70,-.77)--(6.30,-.77) node[midway,below=3pt] {$B$};
\draw[proof brace,ucol] (8.75,-.77)--(10.25,-.77) node[midway,below=3pt,text=ucol] {$U$};
\draw[proof brace,vcol] (10.75,-.77)--(12.25,-.77) node[midway,below=3pt,text=vcol] {$V$};
\draw[proof brace] (8.75,-1.62)--(13.25,-1.62) node[midway,below=3pt] {$X$};
\path (0,-2.42); %
\end{tikzpicture}

\par\smallskip
\begin{tikzpicture}[x=.0385\linewidth,y=.49cm,line cap=round,line join=round,
                    every node/.style={proof label}]
  \draw[black, line width=.6pt]
  (-4.5,2) -- (14.5,2);
\draw[black, dotted, line width=.6pt]
  (14.5,2) -- (16,2);
  \draw[black, line width=.6pt]
  (-4.5,3) -- (14.5,3);
  \draw[black, dotted, line width=.6pt]
  (14.5,3) -- (16,3);
  \draw[black, line width=.6pt]
  (-4.5,2.5) -- (14.5,2.5);
  \draw[black, dotted, line width=.6pt]
  (14.5,2.5) -- (16,2.5);
 \draw[vcol, line width=1.5 pt]
  (-4.5,8.5) -- (-3.25, 8.5) .. controls (-2.5,9) .. (-2.25, 9) .. controls (-2, 9) .. (-1, 7.5) -- (5.5,7.5)  -- (7.5, 5.5) --(10, 5.5) -- (10.5, 5) -- (13.5,5) .. controls (15 ,7) .. (15.2,7);
 \draw[vcol, line width=1.5 pt]
  (-4.5,8) -- (-3, 8) .. controls (-1.5, 9) .. (-1.25, 9) .. controls (-1, 9) .. (-.25, 8) -- (6,8) -- (8, 6) -- (10.5, 6) -- (11, 5.5) -- (13.5,5.5)  .. controls (15 ,7) .. (15.2,7);
  \draw[ucol, line width=1.5 pt]
  (-4.5,7) -- (-1.75, 7) .. controls (-.5, 5.5) .. (-.25, 5.5) .. controls (0, 5.5) .. (0.5, 6) --(2.2,6) -- (2.7,5.5) -- (7, 5.5) -- (8.5,7) --  (11, 7) -- (11.5, 7.5) -- (13.5, 7.5)  .. controls (15 ,7) .. (15.2,7);
  \draw[ucol, line width=1.5 pt]
  (-4.5,6.5) -- (-2.25, 6.5) .. controls (-1.5, 5.5) .. (-1.25, 5.5) .. controls (-1, 5.5) .. (0,6.5) -- (2.7,6.5) -- (3.2, 6) -- (5.5, 6)  -- (6.5,6) -- (8, 7.5) -- (10.5, 7.5) -- (11, 8) -- (13.5, 8) .. controls (15 ,7) .. (15.2,7);
 \draw[bcol, line width=1.5 pt]
  (-4.5,6) -- (-2.25,6) -- (-1.25,7) -- (5.5, 7) -- (7.5, 9) -- (11, 9) -- (11.5, 9) -- (14.5, 9);
 \draw[bcol, dotted, line width=1.5 pt] (16,9) -- (14.5,9);
 \draw[ccol, line width=1.3pt]
  (-4.5, 5.5) -- (-4.25,5.5) .. controls (-3.5,6) .. (-3.25,6) .. controls (-3,6) .. (-2.25,5.5) -- (1,5.5) -- (1.5,5) -- (10,5) -- (11.5, 6.5) -- (11.75, 6.5) .. controls (12, 7) .. (12.15, 7) .. controls (12.3,7) .. (12.55, 6.5) -- (13.5, 6.5)  .. controls (15 ,7) .. (15.2,7);
 \draw[dcol, line width=1.5 pt]
  (-4.5,9) -- (7,9) -- (7.5, 8.5) -- (10, 8.5) -- (11.5, 7) -- (15.2 ,7);
 \draw[graphgray, line width=3 pt](16,7) -- (15,7);
 \draw[black, line width=1.3pt]
  (-4.5,5) -- (1,5) -- (1.5, 5.5) -- (2.2,5.5) -- (3.2,6.5) -- (3.4, 6.5) .. controls (3.6,7) .. (3.8,7) .. controls (4,7) ..  (4.2,6.5) -- (6,6.5) -- (7.5,8) -- (10,8) -- (10.5, 8.5) -- (14.5,8.5) ;
 \draw[black, dotted, line width=1.3pt](16,8.5) -- (14.5,8.5);
 \draw[black, line width=1.3pt]
  (-4.5, 4.5) -- (1,4.5) .. controls (2.75,3.5) .. (3,3.5) .. controls (3.25,3.5) .. (4,4) -- (14.5,4);
 \draw[black, dotted, line width=1.3pt]
 (14.5,4) -- (16,4);
 \draw[black, line width=1.3pt]
  (-4.5,4) -- (1,4) .. controls (1.75,3.5) .. (2,3.5) .. controls (2.25,3.5) .. (4,4.5) -- (14.5,4.5);
 \draw[black, dotted, line width=1.3pt]
 (14.5,4.5) -- (16,4.5);
 \draw[acol, line width=1.3pt]
  (-4.5,3.5) -- (14.5,3.5);
 \draw[acol, dotted, line width=1.3pt]
 (16,3.5) -- (14.5,3.5);

\draw[dotted] (0.5,1) -- (0.5,9.5);
\draw[dotted] (12.8,1) -- (12.8,9.5);
\draw[dotted] (4.5,1) -- (4.5,9.5);
  \foreach \y/\lab/\col in {9/d/dcol,6/b/bcol,5.5/c/ccol,4/j_1/black,3.5/a/acol,2/1/black}
    \node[text=\col,anchor=east] at (-4.65,\y) {$\lab$};
  \draw[proof block] (-5.85,1.95)--(-5.85,3.05)
  node[midway,left] {$P$};
  \foreach \y/\lab/\col in {9/b/bcol,7/W/graphgray,4.5/j_1/black,3.5/a/acol,2/1/black}
    \node[text=\col,anchor=west] at (16.14,\y) {$\lab$};
  \draw[proof block,vcol] (-4.95,7.95)--(-4.95,8.55) node[midway,left] {$V$};
  \draw[proof block,ucol] (-4.95,6.5)--(-4.95,7) node[midway,left] {$U$};
  \draw[proof block] (-5.85,4.90)--(-5.85,5.10) node[midway,left] {$B$};
  \draw[proof block] (-5.85,3.94)--(-5.85,4.56) node[midway,left] {$A$};
  \foreach \l/\r/\lab in {-4.5/.3/S_1,.5/4.4/S_2,4.7/12.6/S_3,13/16/T}
    \draw[proof brace] (\l,1.3)--(\r,1.3) node[midway,below=3pt] {$\lab$};
\end{tikzpicture}
\end{minipage}
\endgroup
    \caption{The induction in Lemma~\ref{lem:component3} for a graph $H$ with $3$ maximal edges. Left: the induced graph $H'$ and its realization $A_{H'}$ in segments $S$ and $T$. Right: the schematic construction of $A_H$ from $A_{H'}$.}
    \label{fig:overlapping-maximal-edges}
\end{figure}

To construct a realization $A_H$ of $H$, we replace
$S$ by three segments
(see Figure~\ref{fig:overlapping-maximal-edges}).

\emph{$S_1$:} Reverse $(b,U)$ next to $c$ and $V$ next to $d$,
obtaining
$(P,a,A,B,c,\bar U,b,\bar V,d)$.

\emph{$S_2$:} Reverse $A$ next to $a$, exchange $B$ with
$(c,\bar U)$, and reverse $B$ next to $b$, obtaining
$(P,a,\bar A,c,\bar U,\bar B,b,\bar V,d)$.

\emph{$S_3$:} Exchange $\bar V$ with $(c,\bar U,\bar B,b)$,
move $d$ below $(\bar U,\bar B,b)$ by crossings, and make
$c$ and $d$ touch. This yields \[(P,a,\bar A,\underbrace{\bar V,c,d,\bar U}_{W},\bar B,b).\]
The curves of $X\cup\{c\}$ now form a consecutive bundle $W$,
and deleting $X$ recovers the order at the end of the old $S$, that is
$(P,a,\bar A,c,\bar B,b)$.

Since the touching between $c$ and $b$ occurs in $S$,
all intersections involving $c$ in $T$ are crossings.
In $T$, replace $c$ by $W$, exchanging the bundle with each
wire crossing $c$ and leaving all other events unchanged.

The old intersections in $S$ are realized in $S_1,S_2$,
and those in $T$ are preserved. Every pair within $W$
meets as required in $S_1$ or $S_3$, while each curve of $X$
crosses every curve of $B\cup\{b\}$ in $S_1,S_2,S_3$ and
every curve of $P\cup\{a\}\cup A$ in $T$.
Thus every pair meets exactly once, with the prescribed
intersection type. Finally, $S_1$ is the required initial
segment for $(c,d)$.
\end{proof}

\begin{proof}[Proof of Theorem~\ref{thm:characterization}]
\emph{Necessity.}
Let $\pi_C$ be the final-order permutation of $C$.
Since crossings reverse the relative order of two curves
and touchings preserve it, we have $K_C=N(\pi_C)$.

We observe that every non-inversion graph without triangles
or $4$-cycles is holy. Indeed, (H1) follows from the
transitivity of the order in $\pi$: if neither $(i,r)$
nor $(r,m)$ is an edge, then $m$ precedes $r$ and $r$
precedes $i$ in $\pi$, contradicting the edge $(i,m)$.
A violation of (H2) would give a triangle by transitivity.
Finally, if $(i,m)$ and $(j,k)$ are edges with $i<j<k<m$,
then (H1) and (H2) force the edges $(j,m)$ and $(i,k)$,
forming a $4$-cycle. Thus (H3) holds as well.

By Lemma~\ref{lem:noC4}, $K_C$ contains no $4$-cycle.
Moreover, three curves $i<j<k$ cannot pairwise touch,
since curve $j$ would separate curves $i$ and $k$
throughout the arrangement, preventing them from touching
without a triple intersection. Therefore $K_C$ is holy.

\smallskip
\noindent\emph{Sufficiency.}
Let $H$ be a holy graph with connected components
$W_1,\ldots,W_t$. By Lemma~\ref{thm:holy-structure}(iii),
every component covers an interval $[m_\ell,n_\ell]$,
and these intervals are pairwise disjoint.
In an initial segment $S$, draw a horizontal curve for
each isolated vertex and, for each nontrivial component,
draw the realization supplied by Lemma~\ref{lem:component3}.

It remains to make every pair of curves belonging to
different components cross exactly once. Choose a standard
simple wiring diagram on $t$ wires in which every pair
of wires crosses once. Replace its $\ell$th wire by a
sufficiently narrow bundle containing the curves of $W_\ell$.
Near a crossing of two bundle wires, schedule all pairwise
crossings between the two bundles at distinct $x$-coordinates.
This produces exactly one crossing for every intercomponent
pair and adds no touching point. The resulting arrangement
realizes $H$.
\end{proof}

If we disregard the ordering of the vertices, we obtain the
following characterization.

\begin{corollary}\label{cor:unordered-characterization}
The touching graphs of simple precisely $1$-intersecting
arrangements of bi-infinite $x$-monotone curves are
precisely the forests of caterpillars.
\end{corollary}

\begin{proof}
Necessity follows from Theorem~\ref{thm:characterization}
and Lemma~\ref{thm:holy-structure}(iii). Conversely, every
caterpillar is a permutation graph~\cite{gervacio2013permutation},
and permutation graphs are closed under disjoint unions.
Thus every forest of caterpillars admits a labeling as a
forest non-inversion graph, which is holy and hence realizable
by Theorem~\ref{thm:characterization} and its proof.
\end{proof}

\begin{proof}[{Proof of the \mainthm{}}]
The cyclic case follows from
Lemmas~\ref{lem:cyclic-structure} and~\ref{lem:realize-cyclic}.
In the acyclic case, the touching graphs are precisely those
realizable by bi-infinite $x$-monotone curves
(Theorem~\ref{thm:monotonization}), namely the forests of
caterpillars (Corollary~\ref{cor:unordered-characterization}).
\end{proof}

\begin{proof}[Proof of Corollary~\ref{cor:extremal-bounds}]
The upper bounds follow from the
\mainthm{} and
Corollary~\ref{cor:unordered-characterization},
since a forest has at most $n-1$ edges, whereas an odd
cycle with pendant vertices has exactly $n$ edges.
A path on $n$ vertices attains the $x$-monotone bound,
while a triangle with $n-3$ pendant vertices attains
the bound for arbitrary bi-infinite curves when $n\geq3$.%
\end{proof}

\section{Allowing disjoint pairs: a reduction to pseudocircles}\label{sec:partial-touching-bound}

We now prove Theorem~\ref{thm:bi-infinite-tangencies}, using a reduction to pseudocircle arrangements.

\subparagraph{From touchings to bigons.}\phantomsection A \emphdef{pseudocircle arrangement} is a family of simple closed curves in which each pair is either disjoint or crosses exactly twice. It is \emphdef{pairwise crossing} if no pair is disjoint, and \emphdef{simple} if no three curves pass through the same point. A \emphdef{bigon}, also called a digon, is a face bounded by exactly two arrangement edges. In particular, a region enclosed by two arcs is not counted unless it is an actual face of the full arrangement. Let $b(\mathcal P)$ denote the number of bigon faces of a pseudocircle arrangement $\mathcal P$.

The following lemma allows for a reduction from arrangements of bi-infinite curves to arrangements of pseudocircles.
\begin{restatable}{lemma}{pseudocircle}\label{lem:pseudocircle-reduction}
Let $C$ be a simple $1$-intersecting arrangement of $n$ arbitrary bi-infinite curves. There is a simple pseudocircle arrangement $\mathcal P$ of $n$ curves such that $t(C)\leq b(\mathcal P)$.

Under the natural correspondence between curves, a pair in $\mathcal P$ crosses twice if and only if the corresponding pair in $C$ intersects. In particular, if $C$ is a simple precisely $1$-intersecting arrangement of arbitrary bi-infinite curves, then $\mathcal P$ is a simple arrangement of pairwise crossing pseudocircles.
\end{restatable}

\begin{figure}[ht]
\centering
\begin{minipage}{0.9\linewidth}
\centering
\begin{tikzpicture}[scale=0.43, line cap=round, line join=round]

\definecolor{cola}{RGB}{25,45,220}    %
\definecolor{colb}{RGB}{80,220,80}    %
\definecolor{colc}{RGB}{10,30,80}     %
\definecolor{cold}{RGB}{90,235,235}   %
\definecolor{cole}{RGB}{255,80,180}   %
\definecolor{colf}{RGB}{170,60,30}    %

\draw[gray!70, dashed, line width=1.4pt, dash pattern=on 6pt off 7pt]
  (6,1.2) ellipse (6.2 and 4.55);
\node[gray!60!blue, font=\large] at (8.4,4.5) {$D$};

\draw[colf, line width=1.3pt]
  (0.6,5.55)
  .. controls +(160:.2) and +(160:1) .. (4,4.45)
  .. controls +(-20:2) and +(90: 1).. (8, 2)
  .. controls +(-90:0.4) and +(90:0.5) .. (7.18, 0)
  .. controls +(-90:1) and +(160:0.9) .. (10.6,-3.5);
\node at (0.25,5.57) {$f$};
\node at (10.85,-3.6) {$f$};

\draw[cole, line width=1.3pt]
  (-1,3.45)
  .. controls (1.6,3.45) and (2.7,3.4) .. (3.4,3.2)
  .. controls (4.2,3.0) and (5.15,2.4) .. (5.15,1.8)
  .. controls (5.15,2.05) and (5.25,.6) .. (5.45,.58)
  .. controls (5.8,.6) and (6.1,2.3) .. (6.85,2.55)
  .. controls (7.9,2.9) and (8.9,2.65) .. (10.65,-.26)
  .. controls (10.95,-.61) and (11.55,-.61) .. (13,.45);
\node at (-1.3,3.45) {$e$};
\node at (13.3,.5) {$e$};

\draw[cola, line width=1.4pt]
  (-1.5,3)
  .. controls (1.2,2.55) and (2.0,1.85) .. (2.55,1.45)
  .. controls +(-30:.6) and +(180:0.6) .. (5.15,0.55)
  .. controls (6.2,0.57) and (6.95,0.5) .. (7.15,-0.1)
  .. controls (7.25,-0.45) and (6.85,-0.7) .. (6.1,-0.85)
  .. controls (5.25,-1) and (4.0,-1.25) .. (3.1,-1.8)
  .. controls (2.05,-2.6) and (0.85,-3) .. (0.95,-3.65);
\node at (-1.9,3) {$a$};
\node at (0.95,-4.1) {$a$};

\draw[colb, line width=1.3pt]
  (2.75,5.8)
  .. controls (3.15,5.2) and (3.45,4.2) .. (3.35,3.0)
  .. controls (3.25,1.85) and (3.15,1.0) .. (2.9,0.25)
  .. controls (2.55,-0.7) and (1.75,-1.4) .. (0.25,-2.05);
\node at (2.7,6.3) {$b$};
\node at (-0.1,-2.15) {$b$};

\draw[cold, line width=1.3pt]
  (-1.0,-0.95)
  .. controls (1.25,-0.7) and (2.0,-0.55) .. (2.9,-0.55)
  .. controls (4.2,-0.55) and (5.0,-0.95) .. (5.55,-1.45)
  .. controls (6.55,-2) .. (12.75,1.5);

\node at (-1.4,-0.95) {$d$};
\node at (13.15,1.7) {$d$};

\draw[colc, line width=1.35pt]
  (-0.5,-1.35)
  .. controls (0.95,-1.0) and (1.85,-1.1) .. (2.55,-1.5)
  .. controls (3.05,-1.8) and (3.65,-2.15) .. (4.25,-2.2)
  .. controls (4.6,-2.22) and (4.95,-1.95) .. (5.2,-1.7)
  .. controls (5.4,-1.5) and (5.55,-1.45) .. (5.8,-1.6)
  .. controls (6.15,-1.82) and (6.3,-2.05) .. (6.7,-2.25)
  .. controls (7.6,-2.7) and (8.8,-2.65) .. (9.8,-2.2)
  .. controls (10.4,-1.9) and (10.7,-1.25) .. (10.95,-0.8)
  .. controls (11.15,-0.45) and (11.25,-0.2) .. (12.5,-1.3);
\node at (-0.8,-1.32) {$c$};
\node at (12.75,-1.45) {$c$};

\draw[dotted, line width=1.2pt] (5.5,.7) circle (0.38);
\draw[dotted, line width=1.2pt] (7.1,0.05) circle (0.38);
\draw[dotted, line width=1.2pt] (5.8,-1.68) circle (0.38);
\draw[dotted, line width=1.2pt] (11.2,-0.52) circle (0.38);

\end{tikzpicture}
\end{minipage}

\vspace{0.5cm}

\begin{minipage}{\linewidth}
\begin{center}
\begin{tikzpicture}[scale=0.45, line cap=round, line join=round]

\definecolor{cola}{RGB}{25,45,220}
\definecolor{colb}{RGB}{80,220,80}
\definecolor{colc}{RGB}{10,30,80}
\definecolor{cold}{RGB}{90,235,235}
\definecolor{cole}{RGB}{255,80,180}
\definecolor{colf}{RGB}{170,60,30}

\begin{scope}[shift={(-6,0)}, xscale=.75]

\clip (6,1.2) ellipse (6.2 and 4.55);

\draw[gray!70, dashed, line width=1.4pt, dash pattern=on 6pt off 7pt]
  (6,1.2) ellipse (6.2 and 4.55);
\node[gray!60!blue, font=\large] at (8.4,4.5) {$D_1$};

\draw[colf, line width=1.3pt]
  (0.6,5.55)
  .. controls +(160:.2) and +(160:1) .. (4,4.45)
  .. controls +(-20:2) and +(90: 1).. (8, 2)
  .. controls +(-90:0.4) and +(90:0.5) .. (7.18, 0)
  .. controls +(-90:1) and +(160:0.9) .. (10.6,-3.5);
\node at (0.25,5.57) {$f$};
\node at (10.85,-3.6) {$f$};

\draw[cole, line width=1.3pt]
  (-1,3.45)
  .. controls (1.6,3.45) and (2.7,3.4) .. (3.4,3.2)
  .. controls (4.2,3.0) and (5.15,2.4) .. (5.15,1.8)
  .. controls (5.15,2.05) and (5.25,.8) .. (5.45,.88)
  .. controls (5.8,.8) and (6.1,2.3) .. (6.85,2.55)
  .. controls (7.9,2.9) and (8.9,2.45) .. (10.65,-.06)
  .. controls (10.95,-.41) and (11.55,-.61) .. (13,.45);
\node at (-1.3,3.45) {$e$};
\node at (13.25,.5) {$e$};

\draw[cola, line width=1.4pt]
  (-1.5,3)
  .. controls (1.2,2.55) and (2.0,1.85) .. (2.55,1.45)
  .. controls +(-30:.6) and +(180:0.6) .. (5.15,0.55)
  .. controls (6.2,0.57) and (6.95,0.5) .. (6.9,-0.1)
  .. controls (6.85,-0.4) and (6.85,-0.7) .. (6.1,-0.85)
  .. controls (5.25,-1) and (4.0,-1.25) .. (3.1,-1.8)
  .. controls (2.05,-2.6) and (0.85,-3) .. (0.95,-3.65);
\node at (-1.8,3) {$a$};
\node at (0.95,-3.9) {$a$};

\draw[colb, line width=1.3pt]
  (2.75,5.8)
  .. controls (3.15,5.2) and (3.45,4.2) .. (3.35,3.0)
  .. controls (3.25,1.85) and (3.15,1.0) .. (2.9,0.25)
  .. controls (2.55,-0.7) and (1.75,-1.4) .. (0.25,-2.05);
\node at (2.7,6.1) {$b$};
\node at (0.05,-2.15) {$b$};

\draw[cold, line width=1.3pt]
  (-1.0,-0.95)
  .. controls (1.25,-0.7) and (2.0,-0.55) .. (2.9,-0.55)
  .. controls (4.2,-0.55) and (5.0,-0.95) .. (5.55,-1.45)
  .. controls (6.55,-2) .. (12.75,1.5);

\node at (-1.3,-0.95) {$d$};
\node at (13.05,1.7) {$d$};

\draw[colc, line width=1.35pt]
  (-0.5,-1.35)
  .. controls (0.95,-1.0) and (1.85,-1.1) .. (2.55,-1.5)
  .. controls (3.05,-1.8) and (3.65,-2.15) .. (4.25,-2.2)
  .. controls (4.6,-2.22) and (4.95,-1.95) .. (5.2,-1.7)
  .. controls (5.4,-1.5) and (5.55,-1.65) .. (5.8,-1.8)
  .. controls (6.15,-2.02) and (6.3,-2.05) .. (6.7,-2.25)
  .. controls (7.6,-2.7) and (8.8,-2.65) .. (9.8,-2.2)
  .. controls (10.4,-1.9) and (10.7,-1.25) .. (10.95,-0.8)
  .. controls (11.15,-0.45) and (11.25,-0.2) .. (12.5,-1.3);
\node at (-0.7,-1.32) {$c$};
\node at (12.7,-1.4) {$c$};

\end{scope}

\begin{scope}[shift={(6,0)},  xscale=.75]

\clip (6,1.2) ellipse (6.2 and 4.55);

\draw[gray!70, dashed, line width=1.4pt, dash pattern=on 6pt off 7pt]
  (6,1.2) ellipse (6.2 and 4.55);
\node[gray!60!blue, font=\large] at (8.4,4.5) {$D_2$};

\draw[colf, line width=1.3pt]
  (0.6,5.55)
  .. controls +(160:.2) and +(160:1) .. (4,4.45)
  .. controls +(-20:2) and +(90: 1).. (8, 2)
  .. controls +(-90:0.4) and +(90:0.5) .. (7.18, 0)
  .. controls +(-90:1) and +(160:0.9) .. (10.6,-3.5);
\node at (0.25,5.57) {$f$};
\node at (10.85,-3.6) {$f$};

\draw[cole, line width=1.3pt]
  (-1,3.45)
  .. controls (1.6,3.45) and (2.7,3.4) .. (3.4,3.2)
  .. controls (4.2,3.0) and (5.15,2.4) .. (5.15,1.8)
  .. controls (5.15,2.05) and (5.25,0) .. (5.45,0)
  .. controls (5.8,0) and (6.1,2.3) .. (6.85,2.55)
  .. controls (7.9,2.9) and (8.9,1.8) .. (10.65,-.36)
  .. controls (11.1,-1.05) and (11.55,-.61) .. (13,.45);
\node at (-1.3,3.45) {$e$};
\node at (13.25,.5) {$e$};

\draw[cola, line width=1.4pt]
  (-1.5,3)
  .. controls (1.2,2.55) and (2.0,1.85) .. (2.55,1.45)
  .. controls +(-30:.6) and +(180:0.6) .. (5.15,0.55)
  .. controls (6.2,0.57) and (7.25,0.5) .. (7.45,-0.1)
  .. controls (7.45,-0.45) and (7.1,-0.7) .. (6.1,-0.85)
  .. controls (5.25,-1) and (4.0,-1.25) .. (3.1,-1.8)
  .. controls (2.05,-2.6) and (0.85,-3) .. (0.95,-3.65);
\node at (-1.8,3) {$a$};
\node at (0.95,-3.9) {$a$};

\draw[colb, line width=1.3pt]
  (2.75,5.8)
  .. controls (3.15,5.2) and (3.45,4.2) .. (3.35,3.0)
  .. controls (3.25,1.85) and (3.15,1.0) .. (2.9,0.25)
  .. controls (2.55,-0.7) and (1.75,-1.4) .. (0.25,-2.05);
\node at (2.7,6.1) {$b$};
\node at (0.05,-2.15) {$b$};

\draw[cold, line width=1.3pt]
  (-1.0,-0.95)
  .. controls (1.25,-0.7) and (2.0,-0.55) .. (2.9,-0.55)
  .. controls (4.2,-0.55) and (5.0,-0.95) .. (5.55,-1.45)
  .. controls (6.55,-2) .. (12.75,1.5);

\node at (-1.3,-0.95) {$d$};
\node at (13.05,1.7) {$d$};

\draw[colc, line width=1.35pt]
  (-0.5,-1.35)
  .. controls (0.95,-1.0) and (1.85,-1.1) .. (2.55,-1.5)
  .. controls (3.05,-1.8) and (3.65,-2.15) .. (4.25,-2.2)
  .. controls (4.6,-2.22) and (4.95,-1.95) .. (5.2,-1.7)
  .. controls (5.4,-1.5) and (5.55,-1.05) .. (5.8,-1.2)
  .. controls (6.15,-1.42) and (6.3,-2.05) .. (6.7,-2.25)
  .. controls (7.6,-2.7) and (8.8,-2.65) .. (9.8,-2.2)
  .. controls (10.4,-1.9) and (10.7,-1.25) .. (10.95,-0.8)
  .. controls (11.15,-0.45) and (11.25,-0.2) .. (12.5,-1.5);
\node at (-0.7,-1.32) {$c$};
\node at (12.7,-1.4) {$c$};

\end{scope}
\node[left=2pt]  at (-5.8,2.6)  {$a$};
\node[right=2pt] at (-5.2,-2.7) {$a$};

\node[left=2pt]  at (-3.3,5.5)  {$b$};
\node[right=2pt] at (-6,-1.7) {$b$};

\node[left=2pt]  at (-5.3,-1.2)  {$c$};
\node[right=2pt] at (2.5,-0.75) {$c$};

\node[left=2pt]  at (-5.5,-.7)  {$d$};
\node[right=2pt] at (2.9,1.3) {$d$};

\node[left=2pt]  at (-5.4,3.5)  {$e$};
\node[right=2pt] at (2.6,-.3) {$e$};

\node[left=2pt]  at (-3.8,5.2)  {$f$};
\node[right=2pt] at (.7,-2.9) {$f$};
\begin{scope}[shift={(12,0)}]
\node[left=2pt]  at (-5.8,2.6)  {$a$};
\node[right=2pt] at (-5.2,-2.7) {$a$};

\node[left=2pt]  at (-3.3,5.5)  {$b$};
\node[right=2pt] at (-6,-1.7) {$b$};

\node[left=2pt]  at (-5.3,-1.2)  {$c$};
\node[right=2pt] at (2.5,-0.75) {$c$};

\node[left=2pt]  at (-5.5,-.7)  {$d$};
\node[right=2pt] at (2.9,1.3) {$d$};

\node[left=2pt]  at (-5.4,3.5)  {$e$};
\node[right=2pt] at (2.6,-.3) {$e$};

\node[left=2pt]  at (-3.8,5.2)  {$f$};
\node[right=2pt] at (.7,-2.9) {$f$};
\end{scope}

\end{tikzpicture}
\end{center}
\end{minipage}
\caption{Top: the arrangement inside $D$. Bottom: the two modified copies inside $D_1$ and $D_2$. Pasting the two disks along the boundaries gives us a sphere.}
\label{fig:doubling-construction}
\end{figure}
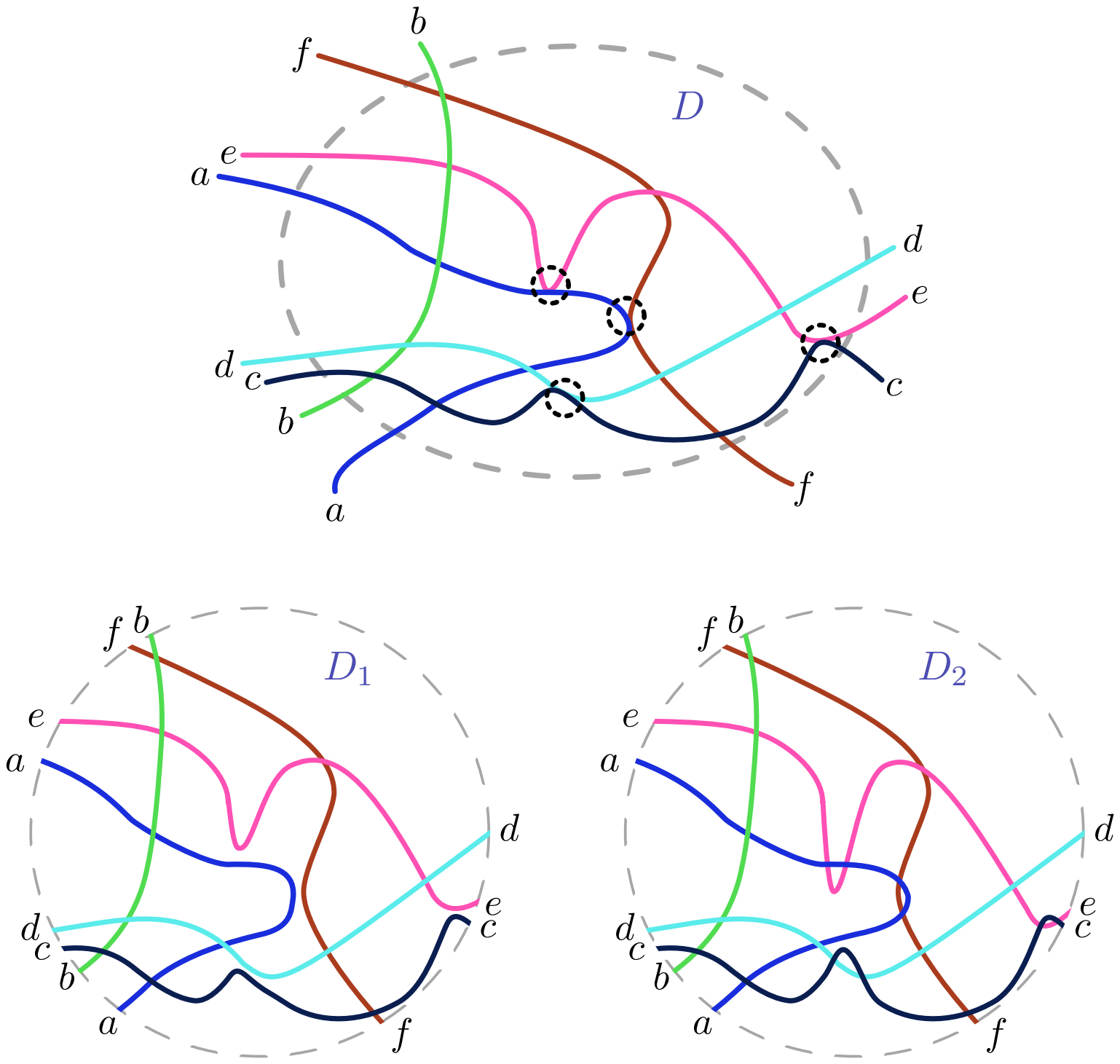

The idea of the construction is to truncate the curves to arcs in a disk $D$ and take two copies $D_1$ and $D_2$ of this disk. For each touching, we separate the two touching curves in $D_1$ and replace their touching by two crossings enclosing a small empty bigon in $D_2$. We leave the original crossings unchanged in both copies. By identifying the boundaries of the two disks, each curve is joined to its copy to form a pseudocircle. In the resulting arrangement, every originally intersecting pair crosses exactly twice, while disjoint pairs remain disjoint. Moreover, every original touching gives rise to a distinct bigon face. See Figure~\ref{fig:doubling-construction} for an illustration. The proof of Lemma~\ref{lem:pseudocircle-reduction} is moved to Appendix~\ref{app:pseudocircle}.

\begin{proof}[Proof of Theorem~\ref{thm:bi-infinite-tangencies}]
By Lemma~\ref{lem:pseudocircle-reduction}, there is an arrangement
$\mathcal P$ of $n$ pseudocircles in which each touching of $C$ corresponds
to a distinct bigon. By Janzer et al.~\cite[Corollary~1.11]{JJMT2025},
$\mathcal P$ can be cut into pseudo-segments (arcs that pairwise intersect
at most once) using $O(n^{3/2})$ cuts in the interiors of arrangement edges.
Every bigon must have a cut on its boundary, and each cut is incident to
at most two bigons. Hence $t(C)=O(n^{3/2})$.
\end{proof}

As we mentioned in the introduction, the same upper bound follows from the result for grounded arrangements in~\cite[Corollary~18]{ackerman2026maximum}. A family of curves is \emphdef{grounded} at a curve $\ell$
if each member has exactly one endpoint on $\ell$
and is otherwise disjoint from $\ell$. Indeed, after truncating
the curves to arcs in a disk, we may shorten one end of each arc beyond
all its intersections and use the boundary of the disk, minus a small
interval containing no remaining endpoint, as a common ground.

\section{Discussion and open problems}\label{sec:discussion}

Conjecture~\ref{conj:main} remains open for simple precisely
$1$-intersecting arrangements of arbitrary Jordan arcs.
Our proof establishes the exact bound $n$ for bi-infinite
curves, but relies crucially on the fact that these curves
can be truncated to arcs with endpoints on the boundary of
a disk. The cyclic order of these endpoints
allows us to distinguish crossings from touchings, leading to strong restrictions on the touching graph.
For arbitrary Jordan arcs, such a representation need not
exist. A natural question is whether similar structural
restrictions can be obtained without this assumption,
potentially leading to a proof of the conjecture.

\bibliographystyle{plainurl}
\bibliography{references}

\appendix

\subparagraph{AI Statement}
\phantomsection
\label{paragraph:AI-statement}

We have used OpenAI's ChatGPT (GPT-6 Astra) during the development of this paper. AI suggested the pseudocircle reduction and developed the monotonization theorem and its proof. The authors take full responsibility for the correctness of all results in the paper. The authors take full responsibility for the correctness of all results in the paper. AI also identified two consequences of existing results that were not explicitly stated in the literature: the $O(n^{3/2})$ upper bound via grounded curves and the $O(n)$ upper bound for precisely $1$-intersecting arrangements of arbitrary bi-infinite curves.

\section{Proof of Lemma~\ref{lem:normalization}}\label{app:normalization}

In this section, we prove Lemma~\ref{lem:normalization}.
\normalize*
\begin{proof}
The $x$-projections of the curves are pairwise-intersecting
intervals, so some vertical line $\ell$ meets every curve.
Choose a sufficiently large round disk $D$ centered on $\ell$
and truncate each curve at its first contact with $\partial D$
in either direction from $\ell$, retaining all intersections.

By $x$-monotonicity, each arc has one endpoint on each
semicircle. Extend the left and right endpoints horizontally
to $-\infty$ and $+\infty$, respectively. These extensions
are pairwise disjoint and introduce no new intersections.
Thus every vertical line meets each curve exactly once.

Since the discarded tails and their replacements lie in the
unbounded face of the same connected arrangement of arcs,
their cyclic order at infinity is unchanged. Hence, after
compactification, the two arrangements have the same rotation
system and are equivalent by a homeomorphism fixing infinity,
which yields the desired homeomorphism of the plane.
\end{proof}

\section{Enumeration of ordered touching graphs}
\label{sec:enumeration}
In this section, we prove Proposition~\ref{prop:enumeration}.

\enumeration*

As noted in Section~\ref{sec:introduction}, the realizable
ordered touching graphs are the non-inversion graphs of
permutations in $\Av_n(123,2143)$. Since the non-inversion
graph determines the permutation uniquely, their enumeration
follows from West~\cite{west1996generating}, and the extremal
count from the enumeration of tree permutations~
\cite{acan2016random}. We give a direct combinatorial proof
using holy graphs.

\begin{lemma}\label{lem:enumerate_all_overlapping}
For $n\geq 2$, the number of holy graphs on $[n]$ with one connected component is $2^{n-2}$.
\end{lemma}

\begin{proof}
Let the consecutive maximal edges be
$e_1=(i_1,j_1),e_2=(i_2,j_2),\ldots,e_k=(i_k,j_k)$,
where $i_1=1$, $j_k=n$, and consecutive edges overlap. The spine has the vertex sequence $i_1,j_1,i_2,j_2,\ldots,i_k,j_k$, with the maximal edges $e_r$ and the \emph{connector} edges $(i_{r+1},j_r)$. It therefore has $2k$ vertices. Every other vertex is a leaf by Lemma~\ref{thm:holy-structure}(iii), and (H2) determines on which side of its spine vertex it can occur.

Once the numbers of leaves assigned, in label order, to the $2k$ spine vertices are fixed, all edges are forced by the holy conditions. To see that this is a bijection, let $A_q$ be the increasing block of leaves at $i_q$ and $B_q$ the increasing block of leaves at $j_q$. Lemma~\ref{thm:holy-structure}(ii)--(iii) implies that the vertices appear in increasing label order as
\[
\begin{split}
&i_1,A_1,B_1,i_2,j_1,A_2,B_2,i_3,j_2,\ldots,i_k,j_{k-1},A_k,B_k,j_k,
\end{split}
\]
where for $k=1$ the sequence is simply $(i_1,A_1,B_1,j_1)$. Indeed, each maximal edge has its interior vertices partitioned into an initial block of neighbors of its left endpoint and a final block of neighbors of its right endpoint. The preceding connector vertex $j_{q-1}$, when present, is the first of the initial block, and the following connector vertex $i_{q+1}$, when present, is the last of the final block. These connectors are consecutive pairs of labels by part (iii).

Conversely, choose any nonnegative integers $|A_1|,|B_1|,\ldots,|A_k|,|B_k|$ summing to $n-2k$. Assign the labels $1,\ldots,n$ in the indicated order, join the consecutive spine vertices along the path $i_1j_1i_2j_2\cdots i_kj_k$, and attach every vertex of $A_q$ to $i_q$ and every vertex of $B_q$ to $j_q$. The resulting graph satisfies (H1): between the endpoints of a maximal edge every vertex is adjacent to one endpoint, and the same is true of each leaf edge; the connector edges have consecutive labels. Condition (H2) holds because every edge goes from a vertex of type $i_q$ or $B_q$ to a vertex of type $j_q$ or $A_q$. Condition (H3) holds because no edge is strictly contained in a maximal edge (all other edges in its interval share an endpoint with it), and every edge is contained in one of the maximal edges. The maximal edges are precisely the prescribed pairs $(i_q,j_q)$, so the leaf counts can be recovered uniquely. This proves the claimed bijection.

Distributing the remaining $n-2k$ vertices among these $2k$ ordered spine positions gives $\binom{n-1}{2k-1}$ possibilities by stars and bars. Since the spine has $2k$ distinct vertices, $1\leq k\leq\lfloor n/2\rfloor$. Therefore the number of connected holy graphs is
\[
    \sum_{k=1}^{\lfloor n/2\rfloor}\binom{n-1}{2k-1}
    =2^{n-2},
\]
the number of odd-cardinality subsets of an $(n-1)$-element set.
\end{proof}

\begin{proof}[Proof of Proposition~\ref{prop:enumeration}]
Set $f(0)=1$ and note that $f(1)=1$. Count holy graphs according to the connected component $M$ containing vertex $1$, and let $k$ be the largest label in $M$.

If $k=1$, then vertex $1$ is isolated, and the remaining vertices support an arbitrary holy graph, giving $f(n-1)$ possibilities. If $k\geq2$, Lemma~\ref{lem:enumerate_all_overlapping} gives $2^{k-2}$ possibilities for $M$, while the vertices $\{k+1,\ldots,n\}$ support an arbitrary holy graph with $n-k$ vertices. Consequently,
\begin{equation}\label{eq:recurrence}
    f(n)=f(n-1)+\sum_{k=2}^{n}2^{k-2}f(n-k).
\end{equation}
Let
\[
    S_n=\sum_{k=2}^{n}2^{k-2}f(n-k).
\]
Then
\[
\begin{aligned}
S_n
&=f(n-2)+\sum_{k=3}^{n}2^{k-2}f(n-k)\\
&=f(n-2)+2\sum_{r=2}^{n-1}2^{r-2}f(n-1-r).
\end{aligned}
\]
Applying \eqref{eq:recurrence} with $n-1$ in place of $n$ gives
\[
    \sum_{r=2}^{n-1}2^{r-2}f(n-1-r)=f(n-1)-f(n-2).
\]
Thus $S_n=2f(n-1)-f(n-2)$,
and substitution into \eqref{eq:recurrence} yields $f(n)=3f(n-1)-f(n-2)$.
With $f(1)=1$ and $f(2)=2$, this is the recurrence for the odd-indexed Fibonacci numbers~\cite{oeisA001519}:
\[
    F_{2n-1}=3F_{2n-3}-F_{2n-5}\qquad(n\geq3).
\]

Hence $f(n)=F_{2n-1}$ for every $n\geq1$.
Since a forest on $n$ vertices has $n-1$ edges if and
only if it is connected, the realizable ordered touching
graphs with $n-1$ edges are precisely the connected
holy graphs.
Lemma~\ref{lem:enumerate_all_overlapping} gives their
number.
\end{proof}

\section{Proof of Lemma~\ref{lem:pseudocircle-reduction}}\label{app:pseudocircle}

In this section we prove Lemma~\ref{lem:pseudocircle-reduction}.

\pseudocircle*
\begin{proof}
We reduce the arrangement to an arrangement of arcs in a disk as described at the beginning of Section~\ref{sec:non-monotone}.

Take two copies $D_1,D_2$ of $D$ and identify their boundaries pointwise. The resulting surface is a sphere. Each arc joins its copy at the corresponding endpoints to form one simple closed curve, so the construction produces exactly $n$ closed curves.

For every original touching, choose a small disk neighborhood containing no other intersection and meeting no third curve. Choose these neighborhoods pairwise disjoint. In $D_1$, separate the two touching arcs locally, removing the touching. In $D_2$, replace the touching by two nearby crossings enclosing a small empty bigon. Leave both copies of every original crossing unchanged, see Figure~\ref{fig:doubling-construction}.

Removing a point from the sphere that does not belong to any of the curves gives us an arrangement $\mathcal P$ of pseudocircles in the plane in which each pair is either disjoint or crosses twice and there is no triple intersection. See Table~\ref{table:crossing}.

\begin{table}[h]
    \centering
    \begin{tabular}{c|ccc}
        Original relation & $D_1$ & $D_2$ & Total crossings \\
        \hline
        Crossing & 1 & 1 & 2 \\
        Touching & 0 & 2 & 2 \\
        Disjoint & 0 & 0 & 0
    \end{tabular}
    \caption{The number of crossings in the two copies
    $D_1$ and $D_2$ for each type of original relation.}
    \label{table:crossing}
\end{table}

Note that every original touching gives a distinct bigon face. Hence $t(C)\leq b(\mathcal P)$, and the stated correspondence between intersecting pairs follows from the table.
\end{proof}

\section{Proof of Lemma~\ref{thm:holy-structure}}\label{app:Lemma17}
In this section we prove Lemma~\ref{thm:holy-structure}.

\holystructure*

\begin{proof}
(i) Since $j$ has the forward edge $(j,m)$, (H2) gives $(i,j)\notin E(G)$, so $(j,k)$ is an edge by (H1) applied to $(i,k)$. Suppose that $j<r<k$. By (H1) applied to $(i,k)$, either $(r,k)$ is an edge, which is strictly contained in $(j,m)$, or $(i,r)$ is an edge. In the latter case, $(r,m)$ is not an edge by (H2), so (H1) applied to $(j,m)$ shows that $(j,r)$ is an edge, which is strictly contained in $(i,k)$. Both cases contradict (H3); hence $k=j+1$.

(ii) If $(k,m)$ is not an edge, then $(i,k)$ is an edge by (H1) applied to $(i,m)$, and (i) shows that $(j,k)$ is an edge. But $(j,k)$ is strictly contained in $(i,m)$, contradicting (H3). The second statement is symmetric.

(iii) The claim is trivial if $F$ is a single vertex, so assume $F$ has an edge. Edges sharing a vertex span intersecting intervals, so, as $F$ is connected, the intervals spanned by the edges of $F$ have union $[\min F,\max F]$. By (H1), every vertex strictly between the endpoints of an edge is adjacent to one of them. Hence $F$ covers $[\min F,\max F]$.

Every edge is contained in a maximal edge, and by (H3) this maximal edge shares an endpoint with it. Two distinct maximal edges cannot share a left or a right endpoint, since then one would contain the other, and by (H2) the right endpoint of one cannot be the left endpoint of the other. Hence $b_1<\cdots<b_p$.

Fix $1\leq q<p$ and suppose that $b_q<a_{q+1}$. Since $F$ covers an interval and is connected, some edge of $F$ has endpoints $x\leq b_q<y$. Its maximal container is some $(a_s,b_s)$, but $b_s\leq b_q<y$ if $s\leq q$, and $a_s\geq a_{q+1}>b_q\geq x$ if $s>q$, a contradiction. Hence $a_q<a_{q+1}<b_q<b_{q+1}$, and (i) gives $a_{q+1}=b_q-1$ and $(a_{q+1},b_q)\in E(G)$.

Let $M=\{a_1,b_1,\ldots,a_p,b_p\}$. Every $a_s$ has a forward edge and every $b_t$ a backward edge, so by (H2) every edge of $G[M]$ is of the form $(a_s,b_t)$ with $a_s<b_t$. If $t>s$, this edge contains $(a_s,b_s)$; if $t\leq s-2$, then $a_s>a_{t+1}=b_t-1$, so $a_s\geq b_t$, which is impossible. Hence $t\in\{s-1,s\}$, and $G[M]$ is the path $a_1b_1a_2b_2\cdots a_pb_p$.

Finally, let $x\in F\setminus M$. The maximal container of an edge at $x$ shares an endpoint with it, and this endpoint is not $x$; hence every neighbour of $x$ lies in $M$. Suppose that $x$ has two neighbours. By (H2) they lie on the same side of $x$, say $x<y<y'$; the other case is symmetric. The maximal containers of $(x,y)$ and $(x,y')$ are of the form $(z,y)$ and $(z',y')$ with $z,z'<x$, and $z<z'$ because $y<y'$. Then $z<z'<y<y'$, and (i) gives $y=z'+1$, contradicting $z'<x<y$. Therefore $x$ is a leaf adjacent to a vertex of $M$, and $F$ is a caterpillar with spine $a_1b_1\cdots a_pb_p$.
\end{proof}

\section{Proof of Lemma~\ref{lem:realize-cyclic}}\label{app:cyclic-realization}

In this section, we provide a full proof of Lemma~\ref{lem:realize-cyclic} which we sketched in Section~\ref{sec:cyclic-realization}.
\cyclerealize*
\begin{proof}[Proof of Lemma~\ref{lem:realize-cyclic}]
Let $k=2r+1$ and let $p_0,\ldots,p_{k-1}$ be equally
spaced points on a circle $\mathcal C$, indexed cyclically.
Draw the chords $e_j=[p_j,p_{j+r}]$, $j\in\mathbb Z_k$,
forming the star polygon of step $r$.
Each $e_j$ shares an endpoint with $e_{j-r}$ and $e_{j+r}$.
Since $\gcd(r,k)=1$, their endpoint-sharing graph is a cycle
of length $k$. Every other pair crosses, as their endpoints
alternate on $\mathcal C$. The supporting lines of the
chords are tangent to a smaller concentric circle, so no
three are concurrent.

Identify the cycle vertices of $G$ with these chords and
let $m_j$ count the pendant vertices assigned to $e_j$.
In a sufficiently narrow tube on the side of $e_j$ facing the center of $\mathcal{C}$,
draw $m_j$ auxiliary arcs with endpoints on $\mathcal C$. The chord $e_j$ and its auxiliary arcs form a group.
Choose a short portion of each tube disjoint from all other
tubes, in which the auxiliary arcs pairwise cross and each
touches $e_j$, as illustrated in the right picture of
Figure~\ref{fig:cyclic-realization-construction}.
Outside this portion, the auxiliary arcs run disjointly
along $e_j$ and are drawn straight wherever two tubes meet.

Since the tubes are sufficiently narrow, two tubes meet
only near the intersection of their corresponding chords.
If the original chords cross, every pair of arcs from
the two corresponding groups has alternating endpoints
on $\mathcal C$.
Consider now the chords $e_i$ and $e_{i-r}$ sharing $p_i$.
The inward displacement places the endpoints of their
auxiliary arcs on opposite sides of $p_i$ along $\mathcal C$.
Their other endpoints lie near $p_{i+r}$ and $p_{i+r+1}$,
respectively. Hence the endpoints of any pair of arcs from
these two groups alternate whenever at least one is an
auxiliary arc. Since two groups meet only in a single neighborhood where
their arcs are straight, each such pair crosses exactly once. Small perturbations within these regions
avoid triple intersections, while the intersections within
each tube can be realized at distinct points.

Within a larger concentric circle, extend the arcs in
disjoint narrow sectors around their endpoints on
$\mathcal C$. At each $p_i$, choose the order of the two
extensions so that $p_i$ becomes a touching between
$e_i$ and $e_{i-r}$, as illustrated in the left picture.
All endpoints on the larger circle are now distinct, so
we can extend the curves radially to infinity without
introducing new intersections. The resulting arrangement
is simple, precisely $1$-intersecting, and realizes $G$.
\end{proof}
\end{document}